\documentclass[11pt]{article}
\usepackage[margin=1in]{geometry}
\usepackage{amsmath,amssymb,amsthm}
\usepackage{graphicx}
\usepackage{array}
\usepackage{booktabs}
\usepackage{xcolor}
\usepackage[font=small]{caption}
\usepackage{placeins}
\usepackage{listings}
\usepackage[colorlinks=true,linkcolor=blue,citecolor=blue,urlcolor=blue]{hyperref}
\graphicspath{{./}}

\newtheorem{theorem}{Theorem}
\newtheorem{lemma}{Lemma}

\theoremstyle{remark}

\newcommand{\cA}{\mathcal{A}}
\newcommand{\cB}{\mathcal{B}}
\newcommand{\cR}{\mathcal{R}}
\newcommand{\HS}{\mathrm{HS}}
\newcommand{\cD}{\boldsymbol{\mathcal{D}}}
\newcommand{\eps}{\boldsymbol\varepsilon}
\newcommand{\sig}{\boldsymbol\sigma}
\newcommand{\dd}{\cdot\!\cdot}
\definecolor{blockA}{HTML}{1F5FA8}
\definecolor{blockB}{HTML}{C0392B}
\definecolor{blockC}{HTML}{1E7D45}
\newcommand{\bA}[1]{\textcolor{blockA}{#1}}
\newcommand{\bB}[1]{\textcolor{blockB}{#1}}
\newcommand{\bC}[1]{\textcolor{blockC}{#1}}
\newcommand{\z}{\textcolor{black!35}{\cdot}}
\newcommand{\ninemat}[1]{\mbox{\footnotesize$\arraycolsep=3pt\renewcommand{\arraystretch}{1.25}\left(\begin{array}{ccccccccc}#1\end{array}\right)$}}

\title{The bulk and shear moduli of planar\\ two-phase elastic isotropic composites.\\
Part I: the $G$-closure bounds and their attainability}
\author{L.~V.~Gibiansky\\ \small QuantPharm LLC,\\ \small North Potomac, MD, USA}
\date{December 2026}

\hypersetup{pdftitle={The bulk and shear moduli of planar two-phase elastic isotropic composites. Part I: the G-closure bounds and their attainability},pdfauthor={L. V. Gibiansky}}
\begin{document}
\emergencystretch=1.5em
\maketitle

\begin{abstract}
We consider the pairs $(K_*,\mu_*)$ of the effective bulk and shear moduli of planar isotropic composites of two
isotropic elastic phases taken in any proportion, the isotropic part of the $G$-closure.  The coupled bounds of Cherkaev
and Gibiansky restrict these pairs for prescribed volume fractions.  Their union over all volume fractions restricts the $G$-closure.  We found that it is
the region between two hyperbolas.  Each hyperbola passes through the two points of the phases and a third point of the plane $(K_*,\mu_*)$, which is given explicitly.  We also prove this bound directly by the translation method, without the bounds for prescribed volume fractions: 
each of the four boundary curves (two for each ordering of the phases) follows from one explicit translation matrix.  
For badly ordered phases the bound is attained by laminates of rank three on its whole boundary, and the isotropic
part of the $G$-closure is found completely.  For well-ordered phases, composites that attain the bounds are not known.  
For one pair of well-ordered phases, we compared three types of structures numerically to find the ones that are closest to the boundary. 
For the investigated example, the structures that we found attain about $96.6$ per cent of the area of the bound, 
and the largest difference between the bound and these structures is $3.3$ per cent (lower curve) and $4.5$ per cent (upper curve) 
of the shear modulus.
\end{abstract}

\section{Introduction}
The effective bulk modulus $K_*$ and shear modulus $\mu_*$ of an isotropic composite of two isotropic elastic phases
with prescribed volume fractions are restricted by the Hashin--Shtrikman bounds when the phases are well ordered, that is
when one phase has the larger bulk and the larger shear modulus (\cite{HS63} in three dimensions; \cite{Hill64} for the
bulk modulus and \cite{Hashin65} for the bulk and shear moduli of fibre-reinforced, that is planar, composites).  When
the phases are badly ordered, the same bounds hold for $K_*$ \cite{Hill64,Hill63}, and $\mu_*$ is restricted by the Walpole
bounds (\cite{Walpole66} in three dimensions, \cite{Walpole69} in the planar case).  For planar elasticity Cherkaev and
Gibiansky \cite{CG93} proved \emph{coupled} bounds by the translation method: the set of possible pairs $(K_*,\mu_*)$ is
bounded by the two bounds on $K_*$ and by two fractional-linear curves that cut two corners off the rectangle of the
separate bounds.  The translation method is described in \cite{MiltonBook,CherkaevBook} and its application to this
problem in \cite{Gibiansky99} and \cite[Sect.~16.2]{CherkaevBook}.  In three dimensions coupled bounds were obtained by
Berryman and Milton~\cite{BM88} and, by the translation method, by Kern~\cite{Kern26}.

In the terminology of Lurie and Cherkaev \cite{LC84c,LC84a}, the set of effective tensors of all composites of given
phases is the $G$-closure, and the set for phases taken in prescribed volume fractions is the $G_m$-closure.  We consider
only their isotropic parts.  We denote by $G_m(f_1)$ the set of pairs $(K_*,\mu_*)$ of the isotropic effective tensors
of composites of the two phases with the volume fraction $f_1$ of the first phase, and
$G=\bigcup_{0\le f_1\le1}G_m(f_1)$. For two-dimensional elasticity the coupled bounds of \cite{CG93} are outer bounds on $G_m(f_1)$; it is not known whether they are exact \cite[Sect.~16.2.2]{CherkaevBook}.

The $G$-closure is simpler than the $G_m$-closure in one respect: a point of its boundary is a pair of moduli that cannot be
improved by changing the volume fractions, and the structures that attain it may use the volume fraction as a free
parameter. We obtain the bounds on the $G$-closure by two methods: as the union of the bounds on the $G_m$-closure, and directly by the translation method.  The first method was used in~\cite{GL93,GL97} for the complex moduli of viscoelastic composites. 
For badly ordered phases the bounds are exact: they are attained by rank-3 laminates.
For well-ordered phases no composites are known that attain the bounds.  We explore several types of composites numerically: they come close to the bounds, but none of the structures found attains them.

The companion paper~\cite{G3D} treats the same problem in three dimensions.  The present paper is also the first one
of a series on planar composites; the bounds on $G_m(f_1)$ for prescribed volume fractions and their attainability will be studied in the subsequent papers.
The details of the direct proof and of the numerical calculations are given in Appendices~\ref{sec:crit} and~\ref{sec:num}, and R code for the bound in Appendix~\ref{sec:code}.

\section{The setting and the main results}\label{sec:gm}
\subsection{Basic equations and notation}\label{sec:basic}
Let $\boldsymbol u$ be the displacement, $\eps$ the strain and $\sig$ the
stress.  In plane elasticity
\begin{equation}\label{eq:elast}
\eps=\tfrac12\big(\nabla\boldsymbol u+(\nabla\boldsymbol u)^T\big),\qquad \nabla\cdot\sig=0,\quad\sig=\sig^T,\qquad
\sig=\boldsymbol C(K,\mu)\dd\eps ,
\end{equation}
where $K$ and $\mu$ are the bulk and the shear moduli.  In the space of the symmetric tensors we take the orthonormal basis
\begin{equation}\label{eq:basis}
\boldsymbol a_1=\frac{\boldsymbol{ii}+\boldsymbol{jj}}{\sqrt2},\qquad
\boldsymbol a_2=\frac{\boldsymbol{ii}-\boldsymbol{jj}}{\sqrt2},\qquad
\boldsymbol a_3=\frac{\boldsymbol{ij}+\boldsymbol{ji}}{\sqrt2},
\end{equation}
where $\boldsymbol i$, $\boldsymbol j$ are the unit vectors of the axes: $\boldsymbol a_1$ is hydrostatic, $\boldsymbol a_2$ and
$\boldsymbol a_3$ are two orthogonal shears.  In this basis $\eps=(\varepsilon_1,\varepsilon_2,\varepsilon_3)$, and the tensors of
rigidity and of compliance are diagonal,
\begin{equation}\label{eq:CS}
\boldsymbol C(K,\mu)=\begin{pmatrix}2K&0&0\\0&2\mu&0\\0&0&2\mu\end{pmatrix},\qquad
\boldsymbol S=\boldsymbol C^{-1}=\begin{pmatrix}\frac1{2K}&0&0\\0&\frac1{2\mu}&0\\0&0&\frac1{2\mu}\end{pmatrix}.
\end{equation}
The energy is $\eps\dd\boldsymbol C\dd\eps$ as a form of strains and $\sig\dd\boldsymbol S\dd\sig$ as a form of stresses.  We denote by $\langle\cdot\rangle$ the average
over the composite.  The effective tensor $\boldsymbol C_*$, $\boldsymbol S_*=\boldsymbol C_*^{-1}$, is defined by
\begin{equation}\label{eq:eff}
\langle\eps\dd\boldsymbol C\dd\eps\rangle=\langle\eps\rangle\dd\boldsymbol C_*\dd\langle\eps\rangle,\qquad
\langle\sig\dd\boldsymbol S\dd\sig\rangle=\langle\sig\rangle\dd\boldsymbol S_*\dd\langle\sig\rangle .
\end{equation}
For an isotropic composite $\boldsymbol C_*=\boldsymbol C(K_*,\mu_*)$.

The phases have the moduli $(K_1,\mu_1)$ and $(K_2,\mu_2)$, all positive, and the volume fractions $f_1$ and $f_2=1-f_1$. 
 In the plane of the moduli $(K,\mu)$ the phases are represented by the two \emph{phase points} $P_1=(K_1,\mu_1)$ and $P_2=(K_2,\mu_2)$. We number the phases
so that $K_1>K_2$.  The phases are \emph{well ordered} if $\mu_1>\mu_2$ and \emph{badly ordered} if $\mu_1<\mu_2$.   We write $\mu_{\min}$, $\mu_{\max}$ for the smaller and the larger of
$\mu_1,\mu_2$.  

The cases $K_1=K_2$ and $\mu_1=\mu_2$ are trivial: $G$ is the straight line between the points $P_1$ and $P_2$.

\subsection{The main results}\label{sec:main}
Every hyperbola in the plane $(K_*,\mu_*)$ that passes through the two phase points and has the asymptotes parallel to the axes is given, with a constant $c$, by the equation
\begin{equation}\label{eq:curve}
\mu_*=\mu_2+(\mu_1-\mu_2)\,\frac{\tau_K}{\tau_K+c\,(1-\tau_K)},\qquad \tau_K=\frac{K_*-K_2}{K_1-K_2} .
\end{equation}
It passes also through a point $(K_0,\mu_0)$ if
\begin{equation}\label{eq:c0}
c=\frac{(K_0-K_2)(\mu_1-\mu_0)}{(K_1-K_0)(\mu_0-\mu_2)} .
\end{equation}
The bound for the set $G$ is the region between two such hyperbolas, the \emph{lower curve} and the \emph{upper curve}, for $K_2\le K_*\le K_1$ (Fig.~\ref{fig:bounds}c,\,d).  Table~\ref{tab:third} gives the \emph{third point} $(K_0,\mu_0)$ of each curve. 
\begin{table}[htbp]\centering\small
\caption{The bound: the third points $(K_0,\mu_0)$ of the two hyperbolas~(\ref{eq:curve}).  The condition and the numbers $y_0$, $z_0$ are given in~(\ref{eq:W2})--(\ref{eq:z0}).}\label{tab:third}
\begin{tabular}{lllll}
\toprule
phases & curve & case & $K_0$ & $\mu_0$\\
\midrule
badly ordered & lower & always & $-\mu_1$ & $-\dfrac{K_1\mu_1}{K_1+2\mu_1}$\\[9pt]
 & upper & always & $-\mu_2$ & $-\dfrac{K_2\mu_2}{K_2+2\mu_2}$\\[7pt]
\midrule
well ordered & lower & always & $-\mu_1$ & $-\dfrac{K_1\mu_2}{K_1+2\mu_2}$\\[9pt]
 & upper & 1. (\ref{eq:W2}) holds & $-\mu_2$ & $-\dfrac{K_2\mu_1}{K_2+2\mu_1}$\\[9pt]
 & & 2. otherwise & $-y_0$ & $-z_0$\\
\bottomrule
\end{tabular}
\end{table}

The condition of the first case is
\begin{equation}\label{eq:W2}
\mu_1^2\,(K_1+\mu_2)(K_2+\mu_2)\ \le\ \mu_2\,(K_1+\mu_1)\bigl[K_2(\mu_1+\mu_2)+2\mu_1\mu_2\bigr] .
\end{equation}
In the second case
\begin{equation}\label{eq:y0}
\begin{gathered}
y_0=\frac{\mu_1}A\Big[K_1\mu_1\mu_2+\sqrt{K_1\mu_2\,(K_1\mu_1^2\mu_2+K_2A)}\,\Big],\\
A=K_1K_2(\mu_1+\mu_2)+K_1\mu_1(\mu_1+2\mu_2)+\mu_1\mu_2(K_2+\mu_1),
\end{gathered}
\end{equation}
and
\begin{equation}\label{eq:z0}
\begin{gathered}
z_0=\mu_1\,\frac{K_1\,g-h}{(K_1+2\mu_1)\,g+h},\\
g=(K_2+\mu_1)(\mu_1-\mu_2)\,y_0,\qquad h=\mu_1\mu_2(K_1-K_2)(\mu_1-y_0) .
\end{gathered}
\end{equation}

\begin{theorem}[Badly ordered phases]\label{th:bad}
Let $K_1>K_2$ and $\mu_1<\mu_2$.  Then $G$ is the closed region $\cB$ between the lower and the upper curve of Table~\ref{tab:third}.  They are the curves of the rank-3 laminates~(\ref{eq:HS}) of Section~\ref{sec:badly} with the matrix of phase~1 and of phase~2, respectively, and every point of $G$ is attained by a laminate.
\end{theorem}

\begin{theorem}[Well-ordered phases]\label{th:well}
Let $K_1>K_2$ and $\mu_1>\mu_2$.  Then $G$ lies in the closed region $\cB$ between the lower and the upper curve of Table~\ref{tab:third}.
\end{theorem}

The bounds are proved in Section~\ref{sec:g}, and the attainability for badly ordered phases in Section~\ref{sec:badly}.
For well-ordered phases we do not know whether the bound is attained, and in Section~\ref{sec:well} we compare it with composites.
R code that computes the two curves is given in Appendix~\ref{sec:code}.

\subsection{The plane of the \texorpdfstring{$Y$}{Y}-transformed moduli}\label{sec:Yplane}
The $Y$-transformation of an effective modulus $x_*$ ($x=K$ or $\mu$) and its inverse are
\begin{equation}\label{eq:Y}
y_x=-f_2x_1-f_1x_2-\frac{f_1f_2(x_1-x_2)^2}{x_*-f_1x_1-f_2x_2},\qquad
x_*=f_1x_1+f_2x_2-\frac{f_1f_2(x_1-x_2)^2}{y_x+f_2x_1+f_1x_2}
\end{equation}
(see \cite{CG92} and \cite[Sect.~19.1]{MiltonBook}).  We call $y_K$ and $y_\mu$ the \emph{$Y$-moduli} of the composite, and the plane with the coordinates $(y_K,y_\mu)$ the \emph{$Y$-plane}.  The map $x_*\mapsto y_x$ is increasing and takes the interval
between the harmonic and the arithmetic means of $x_1,x_2$ onto $[0,\infty]$.
Let us consider a point $Q=(y_K,y_\mu)$ of the $Y$-plane and let $f_1$ vary.  By the second formula~(\ref{eq:Y}),
\begin{equation}\label{eq:Yratio}
\frac{x_*-x_2}{x_1-x_*}=\frac{f_1}{f_2}\;\frac{y_x+x_2}{y_x+x_1},\qquad x=K,\ \mu .
\end{equation}
The factor $f_1/f_2$ is the same for $K$ and for $\mu$, so it drops out when we divide the equality for $K$ by the equality for $\mu$:
\begin{equation}\label{eq:Yratio2}
\frac{(K_*-K_2)(\mu_1-\mu_*)}{(K_1-K_*)(\mu_*-\mu_2)} = \frac{(y_K+K_2)(y_\mu+\mu_1)}{(y_K+K_1)(y_\mu+\mu_2)} .
\end{equation}
So for a pair $(K_*,\mu_*)$ with $K_2<K_*<K_1$ and $\mu_*$ strictly between $\mu_1$ and $\mu_2$, and for a point of the
$Y$-plane with $y_K>-K_2$ and $y_\mu>-\mu_{\min}$, let
\begin{equation}\label{eq:c}
c(K_*,\mu_*)=\frac{(K_*-K_2)(\mu_1-\mu_*)}{(K_1-K_*)(\mu_*-\mu_2)},\qquad
\psi(y_K,y_\mu)=\frac{(y_K+K_2)(y_\mu+\mu_1)}{(y_K+K_1)(y_\mu+\mu_2)} .
\end{equation}
Both functions are positive, and $c(K_*,\mu_*)$ is the constant~(\ref{eq:c0}) of the hyperbola~(\ref{eq:curve}) through the point $(K_*,\mu_*)$.  If $y_K$, $y_\mu$ are the $Y$-moduli of $K_*$, $\mu_*$, then $c(K_*,\mu_*)=\psi(y_K,y_\mu)$.

When $f_1$ runs from $0$ to $1$, $f_1/f_2$ runs over all positive numbers, and by~(\ref{eq:Yratio}) the pair
of moduli with the $Y$-moduli $Q$ runs along the whole curve $c(K_*,\mu_*)=\psi(Q)$ from the phase point $P_2$ to the phase point $P_1$.  We say that $Q$ draws this curve.  It is the arc of the hyperbola~(\ref{eq:curve}) with $c=\psi(Q)$ between the phase points (a straight line if $c=1$).  At a fixed $K_*$ the value $\mu_*$ moves monotonically towards $\mu_2$ as $c$ increases.  So of two such curves the lower one has the larger $c$ for well-ordered
phases and the smaller $c$ for badly ordered phases.  Equation~(\ref{eq:curve}) can be written as
\begin{equation}\label{eq:pencil}
(K_*-K_2)(\mu_1-\mu_*)=c\,(K_1-K_*)(\mu_*-\mu_2) .
\end{equation}
The point $-Q=(-y_K,-y_\mu)$,
taken as a point of the plane $(K_*,\mu_*)$, also satisfies~(\ref{eq:pencil}) with $c=\psi(Q)$.  So
\begin{equation}\label{eq:three}
\text{the curve drawn by }Q\text{ is the hyperbola through }P_1,\ P_2\text{ and }{-Q}\text{ in the plane }(K_*,\mu_*) .
\end{equation}
Thus $-Q$ is the third point of the curve, and we call $Q$ its \emph{generating point}.  It does not depend on the volume fraction.  The same construction was used in~\cite{GL93,GL97} for the complex moduli of viscoelastic composites: there a point $y$ of the complex $Y$-plane draws an arc of a circle that joins the two phase moduli, and the continuation of this arc passes through the point $-y$.

\emph{Hashin--Shtrikman and Walpole points.}  In the $Y$-plane we use the four points
\begin{equation}\label{eq:points}
\HS_i=\Big(\mu_i,\ \frac{K_i\mu_i}{K_i+2\mu_i}\Big),\qquad
W_i=\Big(\mu_i,\ \frac{K_i\mu_j}{K_i+2\mu_j}\Big),\qquad i=1,2,\quad j=3-i .
\end{equation}
$\HS_i$ is the \emph{Hashin--Shtrikman (HS) point} of phase $i$: for every volume fraction, its image under the inverse
transformation~(\ref{eq:Y}) is the pair of the Hashin--Shtrikman values of $K_*$ and $\mu_*$ in which phase $i$ is the
matrix (the formulas~(\ref{eq:HS}) of Section~\ref{sec:badly}).  In $W_i$ the second coordinate has the form of a
Walpole bound, with the bulk modulus of phase $i$ and the
shear modulus of the other phase; we call $W_1$, $W_2$ the \emph{Walpole points} for both orderings, as in
\cite[Sect.~16.2.2]{CherkaevBook}.  The Hashin--Shtrikman and Walpole bounds are
\begin{equation}\label{eq:box}
\mu_{\min}\le y_K\le\mu_{\max},\qquad \frac{K_2\mu_{\min}}{K_2+2\mu_{\min}}\le y_\mu\le\frac{K_1\mu_{\max}}{K_1+2\mu_{\max}} .
\end{equation}
For well-ordered phases (Fig.~\ref{fig:bounds}b) $\HS_2$ and $\HS_1$ are the lower left and the upper right corners of this rectangle, and $W_1$, $W_2$
lie on its vertical sides $y_K=\mu_1$ and $y_K=\mu_2$, between the corners.  For badly ordered phases (Fig.~\ref{fig:bounds}a) $W_1$
and $W_2$ are the upper left and the lower right corners, and $\HS_1$, $\HS_2$ lie on the vertical sides, between the
corners.  We denote by $K_{HS}^-(f_1)$ and $K_{HS}^+(f_1)$ the values of $K_*$ at $y_K=\mu_{\min}$ and
$y_K=\mu_{\max}$; they are the Hashin--Shtrikman bounds on the bulk modulus.

\subsection{The coupled bounds for prescribed volume fractions}\label{sec:cg}
\begin{figure}[!t]\centering
\includegraphics[width=0.8\textwidth,trim=0 12 0 0,clip]{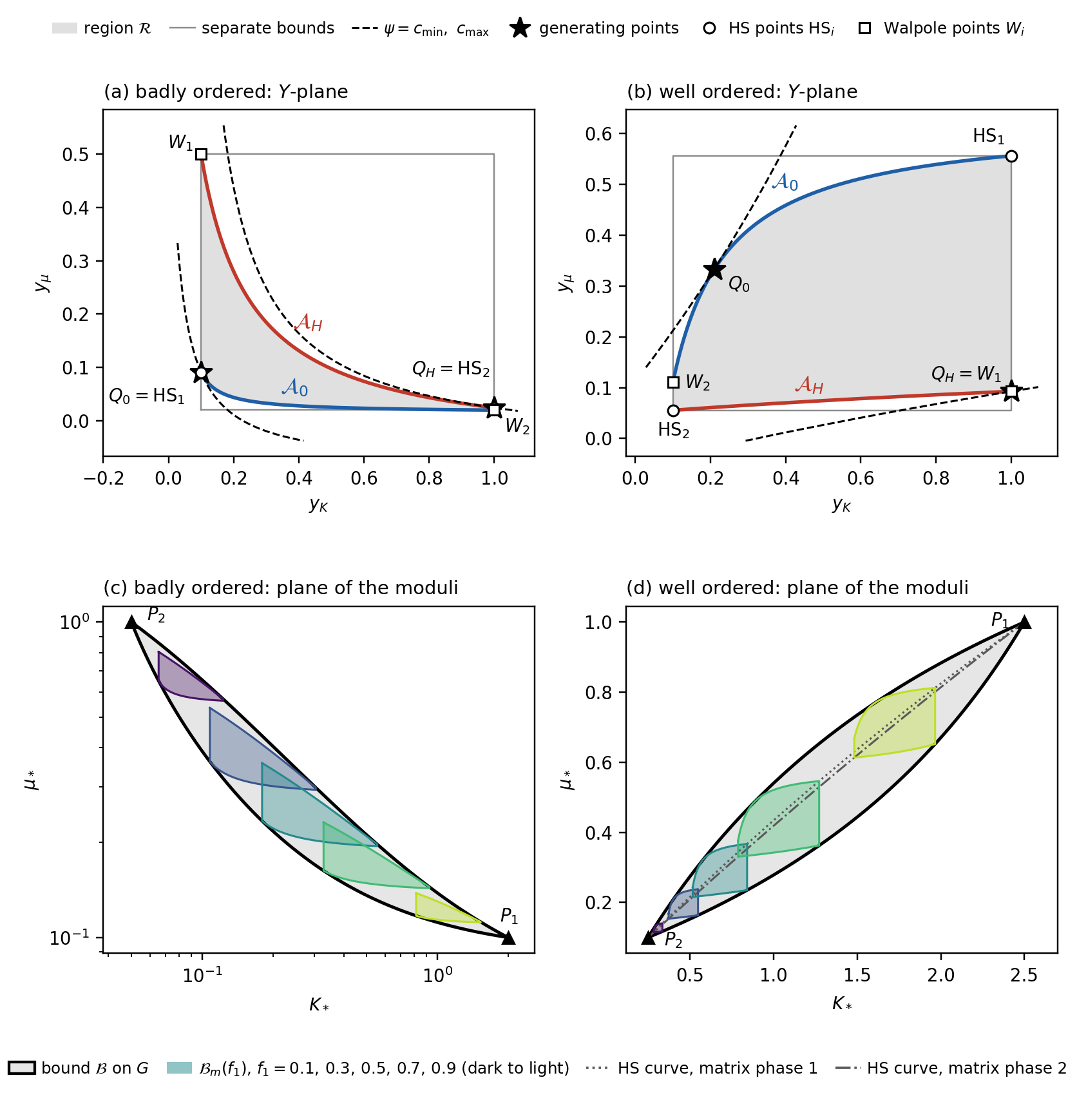}
\caption{The coupled bounds for the badly ordered pair of phases $P_1=(2,1/10)$, $P_2=(1/20,1)$ (left) and the
well-ordered pair $P_1=(5/2,1)$, $P_2=(1/4,1/10)$ (right).  (a), (b): the $Y$-plane, with the region $\cR$, its
two arcs, the HS and the Walpole points, and the generating points $Q_0$, $Q_H$ of Section~\ref{sec:points} with the level
curves of $\psi$ through them.  (c), (d): the plane of the moduli, with the bounds $\cB_m(f_1)$ for five volume fractions
and the bound $\cB$ on $G$; in (c), where both axes are logarithmic, the HS curves of Section~\ref{sec:badly} are the
boundary of $\cB$.  In (a) the points $\HS_2$ and $W_2$ almost coincide.}\label{fig:bounds}
\end{figure}

The coupled bounds of Cherkaev and Gibiansky \cite{CG93} (see also \cite[Sect.~16.2.2]{CherkaevBook}) state that the
$Y$-moduli of every isotropic composite of the two phases lie in a region $\cR$ that does not depend on the volume fractions: they enter only through the
transformation~(\ref{eq:Y}).  This region is bounded by the vertical lines
$y_K=\mu_1$, $y_K=\mu_2$ and by the arcs $\cA_0$ and $\cA_H$ of two hyperbolas over $\mu_{\min}\le y_K\le\mu_{\max}$
(Fig.~\ref{fig:bounds}a,\,b),
\begin{equation}\label{eq:arcs}
\cA_0:\quad\frac1{y_\mu+\mu_1}=a_0+\frac{b_0}{y_K},\qquad\qquad
\cA_H:\quad\frac1{y_\mu+\mu_1}=a_H+\frac{b_H}{y_K+K_1} .
\end{equation}
Each arc joins an HS point to a Walpole point, $\cA_0$ joins $\HS_1$ to $W_2$ and $\cA_H$ joins $\HS_2$ to $W_1$, and this
determines the four constants.  With
\begin{equation}\label{eq:Lam}
\Lambda_p=K_p(\mu_1+\mu_2)+2\mu_1\mu_2,\qquad p=1,2,
\end{equation}
we find
\[
b_0=\frac{\mu_1\mu_2(K_1-K_2)}{2(\mu_1-\mu_2)(K_1+\mu_1)(K_2+\mu_1)},\qquad
b_H=\frac{2\mu_2^2(K_1-K_2)(K_1+\mu_1)(K_1+\mu_2)}{(\mu_1-\mu_2)\,\Lambda_1\Lambda_2} ,
\]
and $a_0$, $a_H$ then follow from one end point of each arc.
(In \cite{CG93} each hyperbola is given by the two end points of its arc and one more point, $(0,-\mu_1)$ for $\cA_0$ and $(-K_1,-\mu_1)$
for $\cA_H$, where both sides of~(\ref{eq:arcs}) are infinite.)

The constants $b_0$ and $b_H$ have the sign of $\mu_1-\mu_2$, so both arcs are monotone, and they lie in the
rectangle~(\ref{eq:box}).  They do not meet: for well-ordered phases
$\cA_0$ is the upper and $\cA_H$ the lower boundary of $\cR$, for badly ordered phases the opposite.

In the plane of the moduli the bound $\cB_m(f_1)$ on $G_m(f_1)$ is the image of $\cR$ under the inverse
transformation~(\ref{eq:Y}), applied to each coordinate (Fig.~\ref{fig:bounds}c,\,d).  The vertical sides become the
lines $K_*=K_{HS}^-(f_1)$ and $K_*=K_{HS}^+(f_1)$, and the arcs become again arcs of hyperbolas, because the transformation
is fractional-linear in each coordinate.  We keep the names \emph{arcs},
\emph{vertical sides}, \emph{HS points} and \emph{Walpole points} for the corresponding parts of the boundary of
$\cB_m(f_1)$.

\section{Proof of the bound on \texorpdfstring{$G$}{G}}\label{sec:g}
We first derive the bound from the coupled bounds for prescribed volume fractions (Sections~\ref{sec:union} and~\ref{sec:points}); this shows where the generating points come from.  Then we prove it without the coupled bounds,
by the translation method (Sections~\ref{sec:direct}--\ref{sec:ess}).

\subsection{The union of the coupled bounds}\label{sec:union}
The union of the bounds $\cB_m(f_1)$, $0<f_1<1$, together with the phase points $P_1$, $P_2$, is a bound on $G$.
In the $Y$-plane (Fig.~\ref{fig:bounds}a,\,b) all the bounds $\cB_m(f_1)$ have the same image $\cR$.  By Section~\ref{sec:Yplane} a point $Q$ of $\cR$ draws the whole curve~(\ref{eq:curve}) with $c=\psi(Q)$ when $f_1$ runs from $0$ to $1$.  So the union consists of these
curves for all $Q$ in $\cR$.  Since $\cR$ is compact and connected, the values of $\psi$ on $\cR$ fill the interval between the minimum and the maximum of $\psi$, and the union, without the phase points, is the set of the pairs with
\begin{equation}\label{eq:un}
\min_{\cR}\psi\ \le\ c(K_*,\mu_*)\ \le\ \max_{\cR}\psi .
\end{equation}
Each of its two boundary curves is drawn by a point of $\cR$ where $\psi$ has its minimum or its maximum.  In the plane of the moduli (Fig.~\ref{fig:bounds}c,\,d) every $\cB_m(f_1)$ touches each of the two curves at one point.

\subsection{The generating points}\label{sec:points}
It remains to find the minimum and the maximum of $\psi$ over $\cR$.  We have
\begin{equation}\label{eq:mono}
\frac{\partial\psi}{\partial y_\mu}=-\frac{(\mu_1-\mu_2)(y_K+K_2)}{(y_K+K_1)(y_\mu+\mu_2)^2} .
\end{equation}
For well-ordered phases $\psi$ decreases with $y_\mu$, and $\cA_H$ is the lower arc; for badly ordered phases $\psi$ increases with $y_\mu$, and
$\cA_H$ is the upper arc.  So in both cases the maximum of $\psi$ over $\cR$ is attained only on $\cA_H$ and the minimum only on $\cA_0$.

Along an arc $y_\mu$ is the function~(\ref{eq:arcs}) of $y_K$, so $\psi$ becomes a rational function of the single variable $y=y_K$.  A direct computation shows that its derivative is positive on $\cA_H$
and on $\cA_0$ it has the sign of the polynomial
\begin{equation}\label{eq:q}
q(y)=A\,y^2-2K_1\mu_1^2\mu_2\,y-K_1K_2\mu_1^2\mu_2
\end{equation}
with $A$ from~(\ref{eq:y0}).  The leading coefficient of $q$ is positive, $q(0)<0$ and $q(\mu_1)=\mu_1^3(K_1+\mu_2)(K_2+\mu_1)>0$.  So it has one positive root
$y_0$, given by~(\ref{eq:y0}), $y_0<\mu_1$, and $q<0$ on $(0,y_0)$, $q>0$ for $y>y_0$.  The number $q(\mu_2)/\mu_2$ is the difference of the right and the left side of~(\ref{eq:W2}), so~(\ref{eq:W2}) is the condition $q(\mu_2)\ge0$.

On both arcs $y_K$ lies between $\mu_1$ and $\mu_2$, that is, $\mu_{\min}\le y_K\le\mu_{\max}$.  On $\cA_H$ the function $\psi$ increases, and its maximum is at the right end
$y_K=\mu_{\max}$.  On $\cA_0$ the place of the minimum depends on where the
stationary point $y_0$ lies relative to this interval; since $y_0<\mu_1$, it is never to the right of it.  If $y_0\le\mu_{\min}$, then $\psi$ increases along the whole
arc $\cA_0$, and its minimum is at the left end $y_K=\mu_{\min}$.  This is always so for badly ordered phases, where $\mu_{\min}=\mu_1$, and for well-ordered phases if $q(\mu_2)\ge0$.
If $y_0>\mu_{\min}$, that is, for well-ordered phases with $q(\mu_2)<0$, then $\psi$ decreases up to $y_0$ and increases after it, and its minimum is at $y_0$; the derivative along the arc
is zero there, so the level curve of $\psi$ is tangent to the arc (Fig.~\ref{fig:bounds}b).
The point of $\cA_0$ with $y_K=y_0$ is $(y_0,z_0)$: (\ref{eq:z0}) is the equation~(\ref{eq:arcs}) of the arc $\cA_0$, which passes through $\HS_1$, solved for $y_\mu$.

We denote by $Q_0$ the point of $\cA_0$ where $\psi$ has its minimum $c_{\min}$, and by $Q_H$ the point of $\cA_H$ where it has its maximum $c_{\max}$.  We have found that for badly ordered phases
\begin{equation}\label{eq:cbad}
Q_0=\HS_1,\quad c_{\min}=\frac{2\mu_1(K_2+\mu_1)}{\Lambda_1};\qquad\quad Q_H=\HS_2,\quad c_{\max}=\frac{\Lambda_2}{2\mu_2(K_1+\mu_2)} .
\end{equation}
Here $c=c_{\min}$ is the lower curve and $c=c_{\max}$ the upper one.  For well-ordered phases the lower curve is $c=c_{\max}$, with $Q_H=W_1$ and
\begin{equation}\label{eq:cwell}
c_{\max}=\frac{(K_2+\mu_1)\,\Lambda_1}{2\mu_2(K_1+\mu_1)(K_1+\mu_2)}.
\end{equation}
The upper curve is $c=c_{\min}$, with $Q_0=W_2$ if $q(\mu_2)\ge0$ and $Q_0=(y_0,z_0)$ if $q(\mu_2)<0$, and
\begin{equation}\label{eq:cwellup}
c_{\min}=\begin{cases}
\dfrac{2\mu_1(K_2+\mu_1)(K_2+\mu_2)}{(K_1+\mu_2)\,\Lambda_2} & \text{if}\ q(\mu_2)\ge0,\\[10pt]
\dfrac{2(K_1+\mu_1)(K_2+\mu_1)}{\mu_1\mu_2}\Big(\dfrac{y_0}{K_1+y_0}\Big)^2 & \text{if}\ q(\mu_2)<0 .
\end{cases}
\end{equation}
(The second value is simplified with $q(y_0)=0$.)  Both cases occur: $q(\mu_2)=1/8$ for $P_1=(1,1)$, $P_2=(1/2,1/2)$, and $q(\mu_2)=-0.0744$ for the well-ordered pair of
Fig.~\ref{fig:bounds}.  The points $-Q_0$ and $-Q_H$ are the third points of Table~\ref{tab:third}.  This proves the following theorem.
\begin{theorem}\label{th:points}
The maximum of $\psi$ over $\cR$ is attained only at the point $Q_H$ of the arc $\cA_H$, and the minimum only at the point $Q_0$ of the arc $\cA_0$; these points and
the values $c_{\max}=\psi(Q_H)$, $c_{\min}=\psi(Q_0)$ are given by~(\ref{eq:cbad})--(\ref{eq:cwellup}).  So the bound $\cB$ of Theorems~\ref{th:bad} and~\ref{th:well} is the union of the bounds $\cB_m(f_1)$, $0<f_1<1$, and of the two phase points.
\end{theorem}
Since the extreme values are attained only at these points, a composite other than the phases lies on a boundary curve of $\cB$ if and only if its $Y$-moduli are the
generating point of this curve.

\subsection{The functionals and the translation method}\label{sec:direct}
So far the bound $\cB$ rests on the bounds of~\cite{CG93} for prescribed volume fractions.  Now we prove it without them.  We have to show that the moduli of every isotropic composite that contains both phases satisfy
\[
c_{\min}\le c(K_*,\mu_*)\le c_{\max}
\]
with the constants~(\ref{eq:cbad})--(\ref{eq:cwellup}).
For such a composite $K_*$ and $\mu_*$ lie strictly between the moduli of the phases, so $c(K_*,\mu_*)$ is defined.
There are four inequalities, two for each ordering of the phases.  We prove them one by one in Sections~\ref{sec:eee}--\ref{sec:ess}.  Each of them follows from one translation matrix, the same for all volume fractions.

\begin{figure}[htbp]\centering
\includegraphics[width=0.86\textwidth,trim=0 12 0 0,clip]{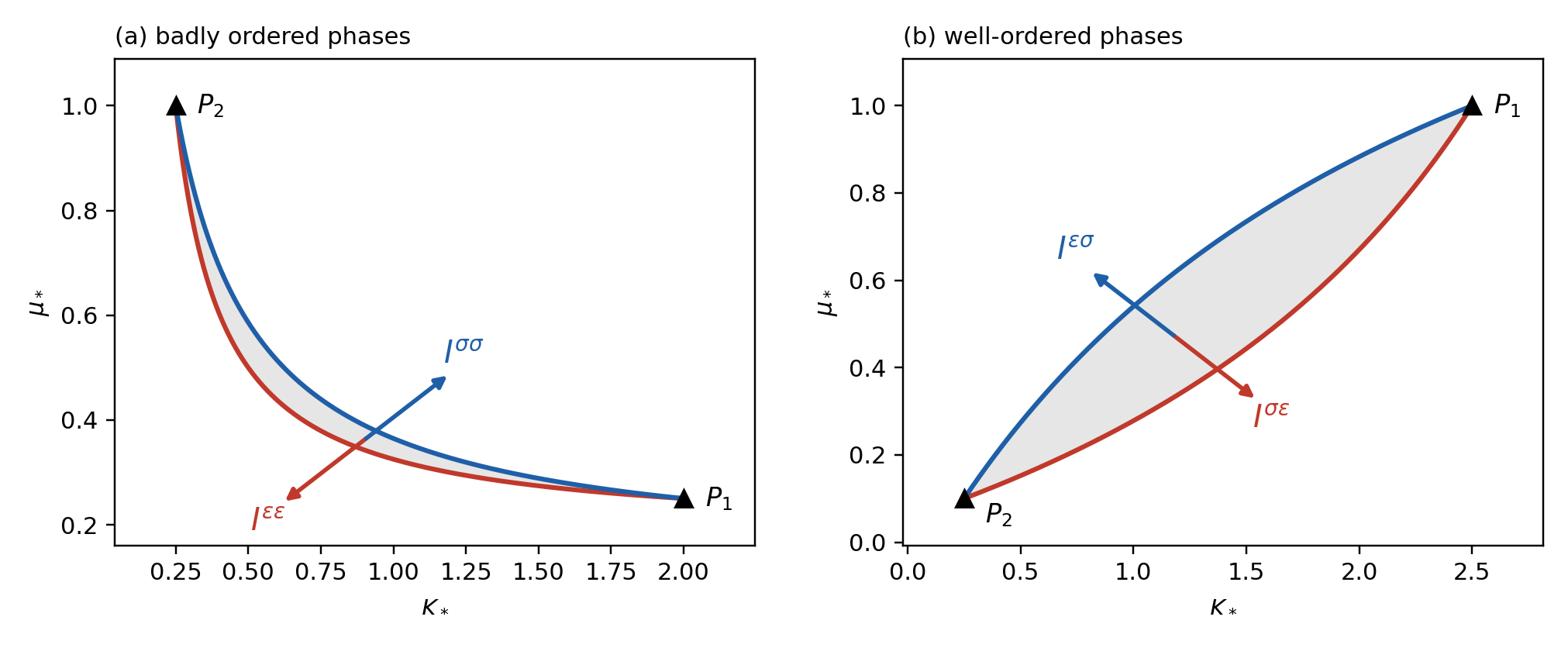}
\caption{The four functionals and the four curves.  An arrow shows the direction in the plane $(K_*,\mu_*)$ in which the functional decreases; its lower bound gives the
curve of the same colour.  (a) $P_1=(2,1/4)$, $P_2=(1/4,1)$; (b) $P_1=(5/2,1)$, $P_2=(1/4,1/10)$.}\label{fig:functionals}
\end{figure}

\emph{The functionals.}  We expose the composite to three fields, one with a hydrostatic mean value and two with orthogonal shear mean values.  For the hydrostatic
field we take a strain or a stress, and for the two shear fields two strains or two stresses.  This gives four functionals, equal to the sums of the three energies:
\begin{equation}\label{eq:four}
\begin{aligned}
I^{\varepsilon\varepsilon}&=\langle\eps\dd\boldsymbol C\dd\eps+\eps'\dd\boldsymbol C\dd\eps'+\eps''\dd\boldsymbol C\dd\eps''\rangle
 =2K_*\,e_1^2+2\mu_*(e_2^2+e_3^2),\\
I^{\sigma\sigma}&=\langle\sig\dd\boldsymbol S\dd\sig+\sig'\dd\boldsymbol S\dd\sig'+\sig''\dd\boldsymbol S\dd\sig''\rangle
 =\tfrac1{2K_*}\,s_1^2+\tfrac1{2\mu_*}(s_2^2+s_3^2),\\
I^{\sigma\varepsilon}&=\langle\sig\dd\boldsymbol S\dd\sig+\eps'\dd\boldsymbol C\dd\eps'+\eps''\dd\boldsymbol C\dd\eps''\rangle
 =\tfrac1{2K_*}\,s_1^2+2\mu_*(e_2^2+e_3^2),\\
I^{\varepsilon\sigma}&=\langle\eps\dd\boldsymbol C\dd\eps+\sig'\dd\boldsymbol S\dd\sig'+\sig''\dd\boldsymbol S\dd\sig''\rangle
 =2K_*\,e_1^2+\tfrac1{2\mu_*}(s_2^2+s_3^2),
\end{aligned}
\end{equation}
where the mean fields are $\langle\eps\rangle=e_1\boldsymbol a_1$, $\langle\eps'\rangle=e_2\boldsymbol a_2$,
$\langle\eps''\rangle=e_3\boldsymbol a_3$ for the strains and $\langle\sig\rangle=s_1\boldsymbol a_1$, $\langle\sig'\rangle=s_2\boldsymbol a_2$,
$\langle\sig''\rangle=s_3\boldsymbol a_3$ for the stresses.  The first superscript is the type of the field with the
hydrostatic mean value, the second one the type of the two fields with the shear mean values.  These are the functionals of~\cite{CG93,Gibiansky99}.  A lower bound on $I^{\varepsilon\varepsilon}$ bounds both moduli from
below, a lower bound on $I^{\sigma\sigma}$ bounds both from above, and the two mixed functionals bound one modulus from below and the other from above.  So each
functional corresponds to one of the four curves, as Fig.~\ref{fig:functionals} and Table~\ref{tab:four} show.

\begin{table}[htbp]\centering\small
\caption{The four curves: the functional, the inequality to be proved, the generating point and the translation.}\label{tab:four}
\begin{tabular}{lllllll}
\toprule
phases & curve & functional & inequality & generating point & translation & Section\\
\midrule
badly ordered & lower & $I^{\varepsilon\varepsilon}$ & $c\ge c_{\min}$ & $Q_0=\HS_1$ & (\ref{eq:Teee}) & \ref{sec:eee}\\
 & upper & $I^{\sigma\sigma}$ & $c\le c_{\max}$ & $Q_H=\HS_2$ & (\ref{eq:Tsss}) & \ref{sec:sss}\\
well ordered & lower & $I^{\sigma\varepsilon}$ & $c\le c_{\max}$ & $Q_H=W_1$ & (\ref{eq:Tsee}) & \ref{sec:see}\\
 & upper & $I^{\varepsilon\sigma}$ & $c\ge c_{\min}$ & $Q_0=W_2$ or $(y_0,z_0)$ & (\ref{eq:Tess}) & \ref{sec:ess}\\
\bottomrule
\end{tabular}
\end{table}

\emph{The matrices.}  We collect the components of the three fields in the basis~(\ref{eq:basis}) in one vector of dimension nine, for example
\[
\boldsymbol E=(\varepsilon_1,\varepsilon_2,\varepsilon_3,\ \varepsilon_1',\varepsilon_2',\varepsilon_3',\ \varepsilon_1'',\varepsilon_2'',\varepsilon_3'')
\]
for three strains; $E_1,\dots,E_9$ are its components.  The functional is $I=\langle\boldsymbol E\cdot\cD\cdot\boldsymbol E\rangle$, where $\cD=\cD_i$ in phase $i$, and $\cD_i$ is a block-diagonal matrix of order nine,
for example $\cD_i=\operatorname{diag}(\boldsymbol C_i,\boldsymbol C_i,\boldsymbol C_i)$ for $I^{\varepsilon\varepsilon}$ and
$\cD_i=\operatorname{diag}(\boldsymbol S_i,\boldsymbol C_i,\boldsymbol C_i)$ for $I^{\sigma\varepsilon}$.  By~(\ref{eq:eff})
$I=\boldsymbol E_0\cdot\cD_*\cdot\boldsymbol E_0$, where $\boldsymbol E_0=\langle\boldsymbol E\rangle$ and $\cD_*$ is the same matrix with the moduli $K_*$, $\mu_*$.  For the mean fields of~(\ref{eq:four})
$\boldsymbol E_0=(e_1,0,0,\ 0,e_2,0,\ 0,0,e_3)$, with $s_k$ in place of $e_k$ for a stress.

\emph{The comparison bound.}  Let $\boldsymbol T$ be a constant symmetric matrix of order nine (the \emph{translation}) with two properties:
\begin{equation}\label{eq:cond}
\text{(i)}\ \ \cD_1-\boldsymbol T\ge0,\quad \cD_2-\boldsymbol T\ge0;\qquad
\text{(ii)}\ \ \langle\boldsymbol E\cdot\boldsymbol T\cdot\boldsymbol E\rangle\ \ge\ \boldsymbol E_0\cdot\boldsymbol T\cdot\boldsymbol E_0
\end{equation}
for all fields $\boldsymbol E$ that satisfy the differential restrictions~(\ref{eq:elast}).  Property (ii) is the quasiconvexity of the form
$\boldsymbol E\cdot\boldsymbol T\cdot\boldsymbol E$.  Then
\[
\boldsymbol E_0\cdot\cD_*\cdot\boldsymbol E_0=\langle\boldsymbol E\cdot\cD\cdot\boldsymbol E\rangle\ \ge\
\langle\boldsymbol E\cdot\boldsymbol T\cdot\boldsymbol E\rangle\ \ge\ \boldsymbol E_0\cdot\boldsymbol T\cdot\boldsymbol E_0
\]
for all $\boldsymbol E_0$, that is
\begin{equation}\label{eq:comp}
\cD_*-\boldsymbol T\ \ge\ 0 .
\end{equation}
The volume fractions do not appear: the composite satisfies the same matrix inequality as the phases.  Milton \cite[Sect.~24.1]{MiltonBook} calls such an
inequality the \emph{comparison bound}, to distinguish it from the translation bound, which contains the volume fractions.  In the plane $(K,\mu)$ the inequality $\cD(K,\mu)-\boldsymbol T\ge0$ describes a set that contains $P_1$ and $P_2$, and then, by~(\ref{eq:comp}),
all composites.  We look for the matrix $\boldsymbol T$ for which this set is the smallest; then $P_1$ and $P_2$ lie on its boundary.  For the proof it is enough to give, for each of the
four inequalities, one matrix with the properties~(\ref{eq:cond}) from which it follows; we need not show that this matrix is the best one.

For the conductivity of two isotropic phases in two dimensions such bounds give the whole $G$-closure \cite[Sect.~24.13]{MiltonBook}.  We have not found an
application of this method to the pair $(K_*,\mu_*)$ in the literature.

\emph{The blocks.}  All matrices $\boldsymbol T$ below have nonzero elements only on the diagonal and at the positions $(1,5)$, $(1,9)$, $(5,9)$, $(2,4)$, $(3,7)$ and
$(6,8)$ (and the symmetric ones).  So $\cD_i-\boldsymbol T$ splits into four blocks, with the rows and columns
\[
\bA{\{1,5,9\}},\qquad \bB{\{2,4\}},\qquad \bB{\{3,7\}},\qquad \bC{\{6,8\}} ,
\]
which are shown by colours.  The blocks $\{2,4\}$ and $\{3,7\}$ are equal.  The mean fields of~(\ref{eq:four}) have only the components $1,5,9$, so the bound comes from the
first block of~(\ref{eq:comp}), and the other blocks are needed only for the conditions~(\ref{eq:cond}).  For the first block we use the simple rule
\begin{equation}\label{eq:rule}
\begin{pmatrix}p&g&g\\g&r&s\\g&s&r\end{pmatrix}\ge0\quad\text{if and only if}\quad p\ge0,\quad r\ge s,\quad r+s\ge0,\quad p\,(r+s)\ge2g^2 ,
\end{equation}
which one gets by replacing the last two variables by their sum and their difference.

\emph{Quasiconvexity.}  The Fourier transformation reduces (ii) to the inequality $\hat{\boldsymbol E}(\boldsymbol k)\cdot\boldsymbol T\cdot\hat{\boldsymbol E}(\boldsymbol k)\ge0$
for every wave vector $\boldsymbol k\ne0$.  We choose the axes so that $\boldsymbol i$ is parallel to $\boldsymbol k$.  Then the Fourier coefficients of the fields are
\begin{equation}\label{eq:fourier}
\hat{\sig}=\begin{pmatrix}0&0\\0&\hat\sigma_{22}\end{pmatrix}=\frac{\hat\sigma_{22}}{\sqrt2}\,(1,-1,0),\qquad
\hat{\eps}=\begin{pmatrix}\hat\varepsilon_{11}&\hat\varepsilon_{12}\\\hat\varepsilon_{12}&0\end{pmatrix}=\frac1{\sqrt2}\,(\hat\varepsilon_{11},\ \hat\varepsilon_{11},\ 2\hat\varepsilon_{12}) ,
\end{equation}
where the vectors are the components in the basis~(\ref{eq:basis}).  Such a choice of the axes is possible because the forms $\boldsymbol E\cdot\boldsymbol T\cdot\boldsymbol E$ below do not change under
the following transformation: the axes are rotated by an angle $\varphi$, and the two shear fields are replaced by their combinations with the coefficients
$\cos2\varphi$, $\pm\sin2\varphi$, which are again strains or stresses (Appendix~\ref{sec:crit}).  So it is enough to substitute~(\ref{eq:fourier}) in
$\boldsymbol E\cdot\boldsymbol T\cdot\boldsymbol E$ and to check that the form obtained is nonnegative.

\subsection{Badly ordered phases, the lower curve: \texorpdfstring{$I^{\varepsilon\varepsilon}$}{three strains}}\label{sec:eee}
Here $K_1>K_2$, $\mu_1<\mu_2$.  We need the lower bounds for both moduli, so all three fields are strains:
\[
\boldsymbol E=(\eps,\eps',\eps''),\qquad \cD_i=\operatorname{diag}(\boldsymbol C_i,\boldsymbol C_i,\boldsymbol C_i) .
\]

\emph{The translation} has four parameters,
\begin{equation}\label{eq:Teee}
\boldsymbol T^{\varepsilon\varepsilon}=\ninemat{
\bA{t_1}&\z&\z&\z&\bA{t_3}&\z&\z&\z&\bA{t_3}\\
\z&\bB{t_2}&\z&\bB{-t_3}&\z&\z&\z&\z&\z\\
\z&\z&\bB{t_2}&\z&\z&\z&\bB{-t_3}&\z&\z\\
\z&\bB{-t_3}&\z&\bB{t_1}&\z&\z&\z&\z&\z\\
\bA{t_3}&\z&\z&\z&\bA{t_2}&\z&\z&\z&\bA{-t_4}\\
\z&\z&\z&\z&\z&\bC{t_2}&\z&\bC{t_4}&\z\\
\z&\z&\bB{-t_3}&\z&\z&\z&\bB{t_1}&\z&\z\\
\z&\z&\z&\z&\z&\bC{t_4}&\z&\bC{t_2}&\z\\
\bA{t_3}&\z&\z&\z&\bA{-t_4}&\z&\z&\z&\bA{t_2}}.
\end{equation}
The parameters $t_3$ and $t_4$ multiply the minors $E_1E_5-E_2E_4$, $E_1E_9-E_3E_7$ and $E_5E_9-E_6E_8$ of the $3\times3$ table of the nine components, with one row for each field.

\emph{Conditions (i)} have the matrix form
\[
\cD_i-\boldsymbol T^{\varepsilon\varepsilon}=\ninemat{
\bA{2K_i{-}t_1}&\z&\z&\z&\bA{-t_3}&\z&\z&\z&\bA{-t_3}\\
\z&\bB{2\mu_i{-}t_2}&\z&\bB{t_3}&\z&\z&\z&\z&\z\\
\z&\z&\bB{2\mu_i{-}t_2}&\z&\z&\z&\bB{t_3}&\z&\z\\
\z&\bB{t_3}&\z&\bB{2K_i{-}t_1}&\z&\z&\z&\z&\z\\
\bA{-t_3}&\z&\z&\z&\bA{2\mu_i{-}t_2}&\z&\z&\z&\bA{t_4}\\
\z&\z&\z&\z&\z&\bC{2\mu_i{-}t_2}&\z&\bC{-t_4}&\z\\
\z&\z&\bB{t_3}&\z&\z&\z&\bB{2K_i{-}t_1}&\z&\z\\
\z&\z&\z&\z&\z&\bC{-t_4}&\z&\bC{2\mu_i{-}t_2}&\z\\
\bA{-t_3}&\z&\z&\z&\bA{t_4}&\z&\z&\z&\bA{2\mu_i{-}t_2}}\ge0,\quad i=1,2 .
\]
Let $t_4\ge0$.  By the rule~(\ref{eq:rule}) the block $\{1,5,9\}$ and the block $\{6,8\}$ give the scalar inequalities
\begin{equation}\label{eq:eee1}
2K_i-t_1\ge0,\qquad 2\mu_i-t_2\ge t_4,\qquad (2K_i-t_1)(2\mu_i-t_2+t_4)\ge2t_3^2,\qquad i=1,2 .
\end{equation}
The block $\{2,4\}$ gives $(2K_i-t_1)(2\mu_i-t_2)\ge t_3^2$, which follows from~(\ref{eq:eee1}), because $2\mu_i-t_2+t_4\le2(2\mu_i-t_2)$.

\emph{Quasiconvexity.}  We substitute the strains~(\ref{eq:fourier}).  The form $2\hat{\boldsymbol E}\cdot\boldsymbol T\cdot\hat{\boldsymbol E}$ splits into two blocks, for
the variables $(\hat\varepsilon_{11},\hat\varepsilon_{11}',2\hat\varepsilon_{12}'')$ and for the variables $(2\hat\varepsilon_{12},2\hat\varepsilon_{12}',\hat\varepsilon_{11}'')$:
\[
\begin{pmatrix}t_1+t_2&0&t_3\\0&t_1+t_2&-t_4\\t_3&-t_4&t_2\end{pmatrix},\qquad
\begin{pmatrix}t_2&0&-t_3\\0&t_2&t_4\\-t_3&t_4&t_1+t_2\end{pmatrix} .
\]
If $t_2>0$ and $t_1+t_2>0$, both are nonnegative under the same condition
\begin{equation}\label{eq:eee2}
(t_1+t_2)\,t_2\ \ge\ t_3^2+t_4^2 .
\end{equation}

\emph{The critical values.}  We choose the parameters so that the third inequality~(\ref{eq:eee1}) for $i=1$ and $i=2$, the second one for $i=1$ (the phase with the
smaller shear modulus) and~(\ref{eq:eee2}) are equalities.  These are four equations for four parameters:
\begin{equation}\label{eq:eee3}
\begin{gathered}
t_2=2\mu_1-t_4,\qquad (2K_1-t_1)\,t_4=t_3^2,\qquad (2K_2-t_1)(\mu_2-\mu_1+t_4)=t_3^2,\\
(t_1+t_2)\,t_2=t_3^2+t_4^2 .
\end{gathered}
\end{equation}
Their solution is
\begin{equation}\label{eq:eee4}
\begin{gathered}
t_4=\frac{2\mu_1(\mu_2-\mu_1)(K_2+\mu_1)}{\Delta_1},\qquad t_1=\frac{K_1+2\mu_1}{\mu_1}\,t_4-2\mu_1,\\
\Delta_1=(\mu_2-\mu_1)(K_1+2\mu_1)+2\mu_1(K_1-K_2)>0,
\end{gathered}
\end{equation}
with $t_2$ and $t_3^2$ from the first two equations~(\ref{eq:eee3}).  All the inequalities needed hold (Appendix~\ref{sec:crit}).

\emph{The bound.}  The first block of $\cD_*-\boldsymbol T\ge0$ gives
\begin{equation}\label{eq:eeeb}
(2K_*-t_1)(\mu_*-\mu_1+t_4)\ \ge\ t_3^2 .
\end{equation}
Since $2K_*-t_1>2K_2-t_1>0$, this is a lower bound for $\mu_*$ at a given $K_*$.  The equality describes a hyperbola with the asymptotes parallel to the axes.  By~(\ref{eq:eee3}) it
passes through $P_1$ and $P_2$, and~(\ref{eq:eee3}),~(\ref{eq:eee4}) show that it passes also through the point
\[
\Bigl(-\mu_1,\ -\frac{K_1\mu_1}{K_1+2\mu_1}\Big)=-\HS_1 :
\]
there the two factors are $-2\mu_1-t_1=-\frac{K_1+2\mu_1}{\mu_1}\,t_4$ and $-\frac{\mu_1}{K_1+2\mu_1}\,(2K_1-t_1)$.  By~(\ref{eq:three}) this is the curve drawn by the HS point $\HS_1=Q_0$.  So~(\ref{eq:eeeb}) is the inequality $c(K_*,\mu_*)\ge c_{\min}$ with the constant~(\ref{eq:cbad}).

\subsection{Badly ordered phases, the upper curve: \texorpdfstring{$I^{\sigma\sigma}$}{three stresses}}\label{sec:sss}
Again $K_1>K_2$, $\mu_1<\mu_2$.  Now we need the upper bounds for both moduli, so all three fields are stresses:
\[
\boldsymbol E=(\sig,\sig',\sig''),\qquad \cD_i=\operatorname{diag}(\boldsymbol S_i,\boldsymbol S_i,\boldsymbol S_i) .
\]

\emph{The translation} has three parameters,
\begin{equation}\label{eq:Tsss}
\boldsymbol T^{\sigma\sigma}=\ninemat{
\bA{-t_1}&\z&\z&\z&\bA{t_2}&\z&\z&\z&\bA{t_2}\\
\z&\bB{t_1}&\z&\bB{-t_2}&\z&\z&\z&\z&\z\\
\z&\z&\bB{t_1}&\z&\z&\z&\bB{-t_2}&\z&\z\\
\z&\bB{-t_2}&\z&\bB{-t_1}&\z&\z&\z&\z&\z\\
\bA{t_2}&\z&\z&\z&\bA{t_1}&\z&\z&\z&\bA{-t_3}\\
\z&\z&\z&\z&\z&\bC{t_1}&\z&\bC{t_3}&\z\\
\z&\z&\bB{-t_2}&\z&\z&\z&\bB{-t_1}&\z&\z\\
\z&\z&\z&\z&\z&\bC{t_3}&\z&\bC{t_1}&\z\\
\bA{t_2}&\z&\z&\z&\bA{-t_3}&\z&\z&\z&\bA{t_1}}.
\end{equation}
The parameter $t_1$ multiplies $-2(\det\sig+\det\sig'+\det\sig'')$, and $t_2$, $t_3$ multiply the same minors as $t_3$, $t_4$ in Section~\ref{sec:eee}.

\emph{Quasiconvexity.}  For the stresses~(\ref{eq:fourier}) the three fields are proportional to the same vector $(1,-1,0)$, so the three determinants and the three
minors are zero.  So $\hat{\boldsymbol E}\cdot\boldsymbol T^{\sigma\sigma}\cdot\hat{\boldsymbol E}=0$ for all $t_1,t_2,t_3$: the condition (ii) holds, and it remains to satisfy the conditions (i).

\emph{Conditions (i)} have the matrix form
\[
\cD_i-\boldsymbol T^{\sigma\sigma}=\ninemat{
\bA{\frac1{2K_i}{+}t_1}&\z&\z&\z&\bA{-t_2}&\z&\z&\z&\bA{-t_2}\\
\z&\bB{\frac1{2\mu_i}{-}t_1}&\z&\bB{t_2}&\z&\z&\z&\z&\z\\
\z&\z&\bB{\frac1{2\mu_i}{-}t_1}&\z&\z&\z&\bB{t_2}&\z&\z\\
\z&\bB{t_2}&\z&\bB{\frac1{2K_i}{+}t_1}&\z&\z&\z&\z&\z\\
\bA{-t_2}&\z&\z&\z&\bA{\frac1{2\mu_i}{-}t_1}&\z&\z&\z&\bA{t_3}\\
\z&\z&\z&\z&\z&\bC{\frac1{2\mu_i}{-}t_1}&\z&\bC{-t_3}&\z\\
\z&\z&\bB{t_2}&\z&\z&\z&\bB{\frac1{2K_i}{+}t_1}&\z&\z\\
\z&\z&\z&\z&\z&\bC{-t_3}&\z&\bC{\frac1{2\mu_i}{-}t_1}&\z\\
\bA{-t_2}&\z&\z&\z&\bA{t_3}&\z&\z&\z&\bA{\frac1{2\mu_i}{-}t_1}}\ge0,\quad i=1,2 .
\]
As in the previous case, for $t_3\ge0$ they are equivalent to the scalar inequalities
\begin{equation}\label{eq:sss1}
\frac1{2K_i}+t_1\ge0,\qquad \frac1{2\mu_i}-t_1\ge t_3,\qquad \Big(\frac1{2K_i}+t_1\Big)\Big(\frac1{2\mu_i}-t_1+t_3\Big)\ge2t_2^2,\qquad i=1,2 .
\end{equation}

\emph{The critical values.}  Now phase~2 has the smaller compliance $1/(2\mu_i)$.  We take the equality in the second inequality for $i=2$ and in the third one for $i=1$ and $i=2$:
\begin{equation}\label{eq:sss2}
\begin{gathered}
t_1=\frac1{2\mu_2}-t_3,\qquad \Big(\frac1{2K_2}+t_1\Big)t_3=t_2^2,\qquad
\Big(\frac1{2K_1}+t_1\Big)\Big(\frac1{2\mu_1}-t_1+t_3\Big)=2t_2^2 .
\end{gathered}
\end{equation}
After the substitution of $t_1$ and the elimination of $t_2$ the terms with $t_3^2$ cancel, and
\begin{equation}\label{eq:sss3}
t_3=\frac{K_2(\mu_2-\mu_1)(K_1+\mu_2)}{2\mu_2\Delta_2},\qquad \Delta_2=K_1K_2(\mu_2-\mu_1)+2\mu_1\mu_2(K_1-K_2)>0 .
\end{equation}
The inequalities needed hold (Appendix~\ref{sec:crit}).

\emph{The bound.}  The first block of $\cD_*-\boldsymbol T\ge0$ gives
\begin{equation}\label{eq:sssb}
\Big(\frac1{2K_*}+t_1\Big)\Big(\frac1{2\mu_*}-t_1+t_3\Big)\ \ge\ 2t_2^2 .
\end{equation}
Since $\frac1{2K_*}+t_1>\frac1{2K_1}+t_1>0$, this is a lower bound for $1/\mu_*$, that is an upper bound for $\mu_*$, at a given $K_*$.  Multiplied by $K_*\mu_*$, the equality is linear in $K_*$ and in $\mu_*$, so it is
again a hyperbola with the asymptotes parallel to the axes.  By~(\ref{eq:sss2}) it passes through $P_1$, $P_2$ and through the point
\[
\Bigl(-\mu_2,\ -\frac{K_2\mu_2}{K_2+2\mu_2}\Big)=-\HS_2 :
\]
there the two factors are $t_1-\frac1{2\mu_2}=-t_3$ and $-\frac1{K_2}-\frac1{2\mu_2}-t_1+t_3=-2(\frac1{2K_2}+t_1)$.  By~(\ref{eq:three}) this is the curve drawn by the HS point $\HS_2=Q_H$,
and~(\ref{eq:sssb}) is the inequality $c(K_*,\mu_*)\le c_{\max}$ with the constant~(\ref{eq:cbad}).

\subsection{Well-ordered phases, the lower curve: \texorpdfstring{$I^{\sigma\varepsilon}$}{a stress and two strains}}\label{sec:see}
Here $K_1>K_2$, $\mu_1>\mu_2$.  The lower curve bounds $\mu_*$ from below and $K_*$ from above, so the hydrostatic field is a stress and the shear fields are strains:
\[
\boldsymbol E=(\sig,\eps',\eps''),\qquad \cD_i=\operatorname{diag}(\boldsymbol S_i,\boldsymbol C_i,\boldsymbol C_i) .
\]

\emph{The translation} has six parameters,
\begin{equation}\label{eq:Tsee}
\boldsymbol T^{\sigma\varepsilon}=\ninemat{
\bA{t_1}&\z&\z&\z&\bA{t_4}&\z&\z&\z&\bA{t_4}\\
\z&\bB{t_2}&\z&\bB{t_5}&\z&\z&\z&\z&\z\\
\z&\z&\bB{t_2}&\z&\z&\z&\bB{t_5}&\z&\z\\
\z&\bB{t_5}&\z&\bB{t_3}&\z&\z&\z&\z&\z\\
\bA{t_4}&\z&\z&\z&\bA{2\mu_2{-}t_6}&\z&\z&\z&\bA{-t_6}\\
\z&\z&\z&\z&\z&\bC{2\mu_2}&\z&\z&\z\\
\z&\z&\bB{t_5}&\z&\z&\z&\bB{t_3}&\z&\z\\
\z&\z&\z&\z&\z&\z&\z&\bC{2\mu_2}&\z\\
\bA{t_4}&\z&\z&\z&\bA{-t_6}&\z&\z&\z&\bA{2\mu_2{-}t_6}}.
\end{equation}
The elements $2\mu_2$ are chosen so that $r=s$ in the rule~(\ref{eq:rule}) for phase~2, the phase with the smaller shear modulus, as in the first equation~(\ref{eq:eee3}).

\emph{Conditions (i)} have the matrix form
\[
\cD_i-\boldsymbol T^{\sigma\varepsilon}=\ninemat{
\bA{\frac1{2K_i}{-}t_1}&\z&\z&\z&\bA{-t_4}&\z&\z&\z&\bA{-t_4}\\
\z&\bB{\frac1{2\mu_i}{-}t_2}&\z&\bB{-t_5}&\z&\z&\z&\z&\z\\
\z&\z&\bB{\frac1{2\mu_i}{-}t_2}&\z&\z&\z&\bB{-t_5}&\z&\z\\
\z&\bB{-t_5}&\z&\bB{2K_i{-}t_3}&\z&\z&\z&\z&\z\\
\bA{-t_4}&\z&\z&\z&\bA{\delta_i{+}t_6}&\z&\z&\z&\bA{t_6}\\
\z&\z&\z&\z&\z&\bC{\delta_i}&\z&\z&\z\\
\z&\z&\bB{-t_5}&\z&\z&\z&\bB{2K_i{-}t_3}&\z&\z\\
\z&\z&\z&\z&\z&\z&\z&\bC{\delta_i}&\z\\
\bA{-t_4}&\z&\z&\z&\bA{t_6}&\z&\z&\z&\bA{\delta_i{+}t_6}}\ge0,\qquad i=1,2,
\]
where $\delta_i=2(\mu_i-\mu_2)$, that is $\delta_1=2(\mu_1-\mu_2)>0$ and $\delta_2=0$.  The scalar inequalities of the blocks $\{1,5,9\}$ and $\{2,4\}$ are
\begin{equation}\label{eq:see1}
\Big(\frac1{2K_i}-t_1\Big)(\mu_i-\mu_2+t_6)\ge t_4^2,\qquad
\Big(\frac1{2\mu_i}-t_2\Big)(2K_i-t_3)\ge t_5^2,\qquad i=1,2,
\end{equation}
with nonnegative factors, and $t_6\ge0$.  We take the equality in all four of them.  The two equalities for the parameters $t_1,t_4,t_6$ leave one of them free, and so do the two equalities for
$t_2,t_3,t_5$.  With two positive parameters $\theta$ and $\eta$ the solution is
\begin{equation}\label{eq:see2}
\begin{aligned}
t_1&=\tfrac1{2K_1}-\kappa\,\theta,&\quad t_6&=(\mu_1-\mu_2)\,\theta,&\quad t_4&=\sqrt{\kappa\,(\mu_1-\mu_2)\,\theta(1+\theta)},\\
t_2&=\tfrac1{2\mu_1}-m\,\eta,& t_3&=2K_2-2(K_1-K_2)\,\eta,& t_5&=\sqrt{2m\,(K_1-K_2)\,\eta(1+\eta)},
\end{aligned}
\end{equation}
where
\[
\kappa=\frac1{2K_2}-\frac1{2K_1}>0,\qquad m=\frac1{2\mu_2}-\frac1{2\mu_1}>0 .
\]

\emph{Quasiconvexity.}  We substitute the stress and the two strains~(\ref{eq:fourier}).  In the variables
$(\hat\sigma_{22},\hat\varepsilon_{11}',2\hat\varepsilon_{12}'')$ the form $2\hat{\boldsymbol E}\cdot\boldsymbol T\cdot\hat{\boldsymbol E}$ has the matrix
\begin{equation}\label{eq:see3}
\begin{pmatrix}t_1+t_2&t_4-t_5&t_4\\t_4-t_5&t_3+2\mu_2-t_6&-t_6\\t_4&-t_6&2\mu_2-t_6\end{pmatrix}\ \ge\ 0 ,
\end{equation}
and for the variables $2\hat\varepsilon_{12}'$, $\hat\varepsilon_{11}''$ it gives the diagonal elements $2\mu_2$ and $t_3+2\mu_2$.  If~(\ref{eq:see3}) holds, then also $t_3+2\mu_2>0$, because $t_6>0$.

\emph{The critical values.}  A larger $\theta$ gives a stronger bound (see below), and the quasiconvexity limits it.  So we take values of $\theta$ and $\eta$ for which the matrix~(\ref{eq:see3}) is nonnegative and singular.  As shown in Appendix~\ref{sec:crit}, such values are
\begin{equation}\label{eq:see6}
\frac{1+\theta}\theta=\frac{K_1(K_2+\mu_1)\,\Lambda_1}{2K_2\mu_2(K_1+\mu_1)(K_1+\mu_2)},\qquad
\frac{1+\eta}\eta=\frac{\mu_1(K_1+\mu_2)\,\Lambda_1}{\mu_2^2(K_1+\mu_1)(K_2+\mu_1)} .
\end{equation}
With these values of $\theta$ and $\eta$ the matrix~(\ref{eq:Tsee}),~(\ref{eq:see2}) has the properties (i) and (ii).

\emph{The bound.}  The first block of $\cD_*-\boldsymbol T\ge0$ gives
\begin{equation}\label{eq:seeb}
\Big(\frac1{2K_*}-t_1\Big)(\mu_*-\mu_2+t_6)\ \ge\ t_4^2 .
\end{equation}
Since $\frac1{2K_*}>\frac1{2K_1}>t_1$, this is a lower bound for $\mu_*$ at a given $K_*$.  The equality describes a hyperbola of the form~(\ref{eq:pencil}) that passes through $P_1$ and $P_2$.  For
any $\theta$ it has $c=\frac{K_2}{K_1}\,\frac{1+\theta}\theta$, so a larger $\theta$ gives a stronger bound.  For the critical value~(\ref{eq:see6}) this is
$c_{\max}$ of~(\ref{eq:cwell}).  So~(\ref{eq:seeb}) is the inequality $c(K_*,\mu_*)\le c_{\max}$, and the hyperbola passes through the point
$-W_1=\bigl(-\mu_1,\,-\frac{K_1\mu_2}{K_1+2\mu_2}\big)$.

\subsection{Well-ordered phases, the upper curve: \texorpdfstring{$I^{\varepsilon\sigma}$}{a strain and two stresses}}\label{sec:ess}
Again $K_1>K_2$, $\mu_1>\mu_2$.  The upper curve bounds $\mu_*$ from above and $K_*$ from below, so the hydrostatic field is a strain and the shear fields are stresses:
\[
\boldsymbol E=(\eps,\sig',\sig''),\qquad \cD_i=\operatorname{diag}(\boldsymbol C_i,\boldsymbol S_i,\boldsymbol S_i) .
\]

\emph{The translation} has the same form as in the previous case, with $\frac1{2\mu_1}$ in place of $2\mu_2$: now the shear fields are stresses, and phase~1 has the smaller shear compliance:
\begin{equation}\label{eq:Tess}
\boldsymbol T^{\varepsilon\sigma}=\ninemat{
\bA{t_1}&\z&\z&\z&\bA{t_4}&\z&\z&\z&\bA{t_4}\\
\z&\bB{t_2}&\z&\bB{t_5}&\z&\z&\z&\z&\z\\
\z&\z&\bB{t_2}&\z&\z&\z&\bB{t_5}&\z&\z\\
\z&\bB{t_5}&\z&\bB{t_3}&\z&\z&\z&\z&\z\\
\bA{t_4}&\z&\z&\z&\bA{\frac1{2\mu_1}{-}t_6}&\z&\z&\z&\bA{-t_6}\\
\z&\z&\z&\z&\z&\bC{\frac1{2\mu_1}}&\z&\z&\z\\
\z&\z&\bB{t_5}&\z&\z&\z&\bB{t_3}&\z&\z\\
\z&\z&\z&\z&\z&\z&\z&\bC{\frac1{2\mu_1}}&\z\\
\bA{t_4}&\z&\z&\z&\bA{-t_6}&\z&\z&\z&\bA{\frac1{2\mu_1}{-}t_6}}.
\end{equation}

\emph{Conditions (i)} have the matrix form
\[
\cD_i-\boldsymbol T^{\varepsilon\sigma}=\ninemat{
\bA{2K_i{-}t_1}&\z&\z&\z&\bA{-t_4}&\z&\z&\z&\bA{-t_4}\\
\z&\bB{2\mu_i{-}t_2}&\z&\bB{-t_5}&\z&\z&\z&\z&\z\\
\z&\z&\bB{2\mu_i{-}t_2}&\z&\z&\z&\bB{-t_5}&\z&\z\\
\z&\bB{-t_5}&\z&\bB{\frac1{2K_i}{-}t_3}&\z&\z&\z&\z&\z\\
\bA{-t_4}&\z&\z&\z&\bA{n_i{+}t_6}&\z&\z&\z&\bA{t_6}\\
\z&\z&\z&\z&\z&\bC{n_i}&\z&\z&\z\\
\z&\z&\bB{-t_5}&\z&\z&\z&\bB{\frac1{2K_i}{-}t_3}&\z&\z\\
\z&\z&\z&\z&\z&\z&\z&\bC{n_i}&\z\\
\bA{-t_4}&\z&\z&\z&\bA{t_6}&\z&\z&\z&\bA{n_i{+}t_6}}\ge0,\qquad i=1,2,
\]
where $n_i=\frac1{2\mu_i}-\frac1{2\mu_1}$, that is $n_1=0$ and $n_2=m>0$ ($\kappa$ and $m$ are the constants of Section~\ref{sec:see}).  The scalar inequalities of the blocks $\{1,5,9\}$ and $\{2,4\}$ are
\begin{equation}\label{eq:ess1}
(2K_i-t_1)\,(n_i+2t_6)\ge2t_4^2,\qquad (2\mu_i-t_2)\Big(\frac1{2K_i}-t_3\Big)\ge t_5^2,\qquad i=1,2,
\end{equation}
with nonnegative factors, and $t_6\ge0$.  Again we take the equality in all four, and with two positive parameters $\theta$ and $\eta$ the solution is
\begin{equation}\label{eq:ess2}
\begin{aligned}
t_1&=2K_2-2(K_1-K_2)\,\theta,&\quad t_6&=\tfrac12m\,\theta,&\quad t_4&=\sqrt{m\,(K_1-K_2)\,\theta(1+\theta)},\\
t_2&=2\mu_2-2(\mu_1-\mu_2)\,\eta,& t_3&=\tfrac1{2K_1}-\kappa\,\eta,& t_5&=\sqrt{2\kappa\,(\mu_1-\mu_2)\,\eta(1+\eta)} .
\end{aligned}
\end{equation}

\emph{Quasiconvexity.}  We substitute the strain and the two stresses~(\ref{eq:fourier}).  In the variables $(\hat\varepsilon_{11},\hat\sigma_{22}')$ and
$(2\hat\varepsilon_{12},\hat\sigma_{22}'')$ the form $2\hat{\boldsymbol E}\cdot\boldsymbol T\cdot\hat{\boldsymbol E}$ has the two matrices
\begin{equation}\label{eq:ess3}
\begin{pmatrix}t_1+t_2&t_5-t_4\\t_5-t_4&t_3+\frac1{2\mu_1}-t_6\end{pmatrix}\ge0,\qquad
\begin{pmatrix}t_2&t_5\\t_5&t_3+\frac1{2\mu_1}\end{pmatrix}\ge0 .
\end{equation}
As shown in Appendix~\ref{sec:crit}, the second matrix is nonnegative if and only if $\eta\le\eta_0$, where
\begin{equation}\label{eq:eta0}
\frac{1+\eta_0}{\eta_0}=\frac{K_1\mu_1(K_2+\mu_1)}{K_2\mu_2(K_1+\mu_1)}>1 .
\end{equation}

\emph{The critical values, the first case.}  The first matrix~(\ref{eq:ess3}) is nonnegative and singular (Appendix~\ref{sec:crit}) for
\begin{equation}\label{eq:ess6}
\frac{1+\theta}\theta=\frac{(K_1+\mu_2)\,\Lambda_2}{2\mu_2(K_2+\mu_1)(K_2+\mu_2)},\qquad
\frac{1+\eta}\eta=\frac{K_1(K_2+\mu_1)\,\Lambda_2}{K_2\mu_1(K_1+\mu_2)(K_2+\mu_2)} .
\end{equation}
For these values the condition $\eta\le\eta_0$ of the second matrix is the inequality~(\ref{eq:W2}), that is $q(\mu_2)\ge0$ (Section~\ref{sec:points}).  So the
values~(\ref{eq:ess6}) can be used in the first case of Table~\ref{tab:third}.

\emph{The critical values, the second case.}  Let $q(\mu_2)<0$.  Then we take $\eta=\eta_0$, so that the second matrix~(\ref{eq:ess3}) is singular, and the largest $\theta$ for which the first one is
nonnegative.  As shown in Appendix~\ref{sec:crit}, it is given by
\begin{equation}\label{eq:ess8}
\frac{1+\theta}\theta=x^2,\qquad x=\frac{\mu_1\,(K_1+y_0)}{y_0\sqrt{2(K_1+\mu_1)(K_2+\mu_1)}} ,
\end{equation}
where $y_0$ is the positive root of $q$.

\emph{The bound.}  In both cases the first block of $\cD_*-\boldsymbol T\ge0$ gives
\begin{equation}\label{eq:essb}
(2K_*-t_1)\Big(\frac1{2\mu_*}-\frac1{2\mu_1}+2t_6\Big)\ \ge\ 2t_4^2 .
\end{equation}
Since $2K_*-t_1>2K_2-t_1>0$, this is an upper bound for $\mu_*$ at a given $K_*$.  The equality describes a hyperbola of the form~(\ref{eq:pencil}) that passes through $P_1$ and $P_2$.  For
any $\theta$ it has $c=\frac{\mu_1}{\mu_2}\,\frac\theta{1+\theta}$, so again a larger $\theta$ gives a stronger bound.  For the critical values~(\ref{eq:ess6}) and~(\ref{eq:ess8}) this is
$c_{\min}$ of~(\ref{eq:cwellup}).  So~(\ref{eq:essb}) is the inequality $c(K_*,\mu_*)\ge c_{\min}$.  In the first case the hyperbola passes through the point
$-W_2=\bigl(-\mu_2,\,-\frac{K_2\mu_1}{K_2+2\mu_1}\big)$, in the second case through $-Q_0$.  This completes the proof of Theorem~\ref{th:well} and of the bounds of Theorem~\ref{th:bad}.\qed

\section{Attainability of the bound}\label{sec:attain}
\subsection{Badly ordered phases}\label{sec:badly}
The two boundary curves of $\cB$ are drawn by the HS points $\HS_1$ and $\HS_2$ (Section~\ref{sec:points}).  Both points are
attained for every volume fraction by rank-3 laminates \cite{CG93,FrancfortMurat86} (see also \cite{Avellaneda87b} and \cite[Ch.~9]{MiltonBook}): a core of
phase $i$ laminated three times with layers of the matrix phase $j=3-i$, with the normals at
$0^\circ,60^\circ,120^\circ$ and equal weights, is isotropic and has the moduli
\begin{equation}\label{eq:HS}
K_*=K_j+\frac{f_i(K_i-K_j)(K_j+\mu_j)}{K_j+\mu_j+f_j(K_i-K_j)},\qquad
\mu_*=\mu_j+\frac{f_i(\mu_i-\mu_j)(\mu_j+\zeta_j)}{\mu_j+\zeta_j+f_j(\mu_i-\mu_j)},
\end{equation}
where $\zeta_j=K_j\mu_j/(K_j+2\mu_j)$ is the second coordinate of $\HS_j$; the $Y$-moduli of~(\ref{eq:HS}) are $\HS_j$
for every $f_i$.  As $f_i$ runs from 0 to 1, these moduli run
along the \emph{HS curve} with the matrix $j$, the curve~(\ref{eq:curve}) with $c=\psi(\HS_j)$.  So both boundary curves of
$\cB$ are attained, and they are the two HS curves.

Mixing two boundary composites with the same bulk modulus, one from each curve, by the same rank-3 laminate, one obtains
all the points between the curves.  So for badly ordered phases $G=\cB$, and this completes the proof of Theorem~\ref{th:bad}.

\subsection{Well-ordered phases}\label{sec:well}
By Section~\ref{sec:points} a composite other than the phases lies on the lower curve of $\cB$ only if its $Y$-moduli are the Walpole point $W_1$, and on the upper curve only if they are the
Walpole point $W_2$ or an interior point of the arc $\cA_0$.  No composites are known that attain the Walpole points or
the points of the arcs other than their HS points.  The honeycomb structures of Sigmund~\cite{Sigmund00} have been observed to come
close to the Walpole points \cite[Sect.~16.2.2]{CherkaevBook}; a similar remark on the Walpole bounds is made in
\cite[Sect.~23.5]{MiltonBook}.  We study
numerically how closely these and other composites approach the two curves, for one pair of phases,
\[
P_1=(K_1,\mu_1)=(5/2,\ 1),\qquad P_2=(K_2,\mu_2)=(1/4,\ 1/10):
\]
both phases have $K/\mu=5/2$, that is the Poisson ratio $0.3$ in plane strain, and phase~1 is ten times stiffer than
phase~2; we call them the stiff and the soft phase.  The bound $\cB$ is the set between the curves~(\ref{eq:curve}) with $c_{\max}=1475/728=2.026099$
(lower curve) and $c_{\min}=0.522773$ (upper curve), Fig.~\ref{fig:bounds}d; the upper curve belongs to the second case of Table~\ref{tab:third}.

We compare three types of structures: laminates (Section~\ref{sec:lam}), the honeycomb structures of Sigmund (Section~\ref{sec:hc}) and optimised honeycomb
cells (Section~\ref{sec:cells}); the results are in Section~\ref{sec:results}.  In all of them the volume fraction is free.  The distance in $\mu_*$, at the same $K_*$, between
a structure and the curve it is compared with is
called the \emph{gap} of this structure.  Different structures are compared at the same $K_*$; for this their gaps are interpolated in $K_*$ (Appendix~\ref{sec:num}).

\subsubsection{Laminates}\label{sec:lam}
A laminate is described by a binary tree.  The leaves are the two phases; every internal vertex laminates its two
children in given proportions with a given normal.  The result is an anisotropic ``crystal'' with the elasticity
tensor $C$.  We make it isotropic in two steps.

\emph{The mirror step.}  $C$ is laminated in equal proportions with its mirror image in a line at an angle
$\alpha$, with the normal along this line or across it; the result $O$ is orthotropic, with the axes of symmetry along
and across the line.

\emph{The polycrystal step.}  The pairs $(K_*,\mu_*)$ of the isotropic polycrystals made of $O$ fill exactly the
rectangle $K_-\le K_*\le K_+$, $\mu_-\le\mu_*\le\mu_+$, and every point of it is attained by laminates of rotated copies
of $O$, in general of infinite rank \cite{ACGMR96}.  So every structure of this section is a laminate of finite or infinite rank; we call these structures \emph{laminate trees}.
The numbers $K_\pm$, $\mu_\pm$ are explicit functions of the elements of $O$, given in Appendix~\ref{sec:num}.

\emph{The search.}  For a given tree and a prescribed $K_*$ we maximise $\mu_+$ (upper curve) or minimise $\mu_-$
(lower curve), subject to $K_-\le K_*\le K_+$.  The variables are the proportions and the normals of all internal
vertices, the angle $\alpha$ and the choice of the normal of the mirror step.  The search is made at $19$ values of $K_*$,
from $\tau_K=0.005$ to $0.995$, where $\tau_K=(K_*-K_2)/(K_1-K_2)$ as in~(\ref{eq:curve}).  The starting
points are random trees and sequential laminates; then the trees themselves are changed and optimised again.  The best trees found have $35$ to $49$ leaves.  The details of the search and an independent check of its results are given in Appendix~\ref{sec:num}.

\subsubsection{Honeycomb structures of Sigmund}\label{sec:hc}
\begin{figure}[htbp]\centering
\includegraphics[width=0.85\textwidth,trim=0 12 0 0,clip]{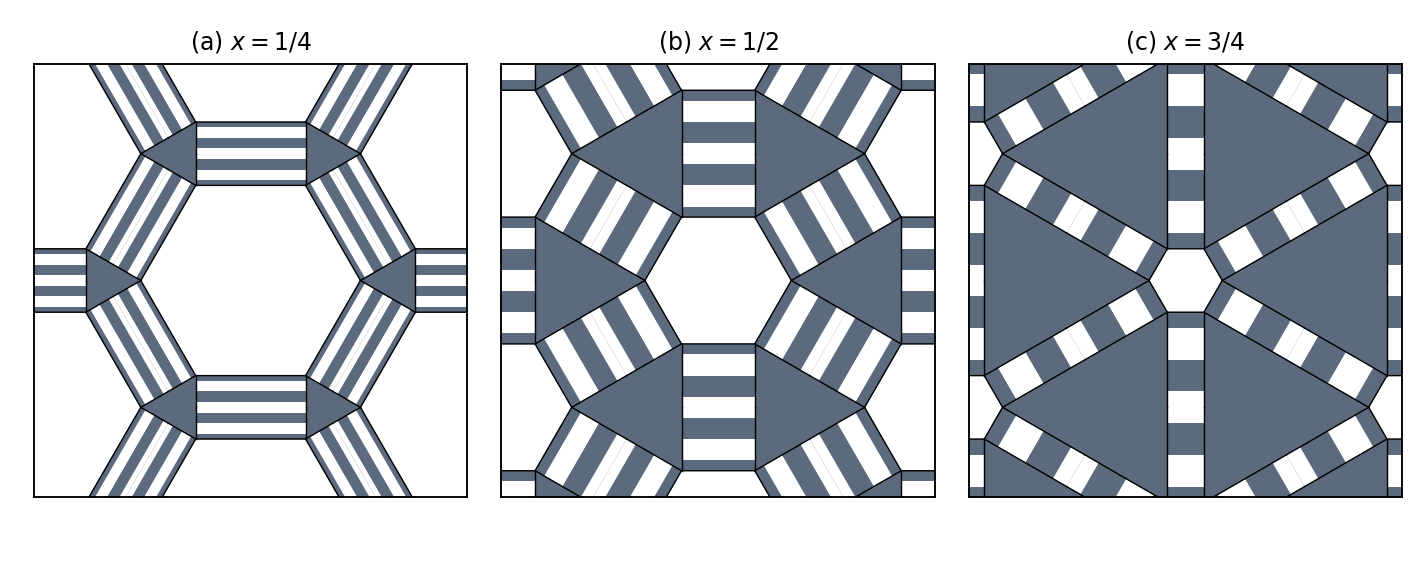}
\caption{The honeycomb structures of Sigmund for three node fractions $x$: the cores (white), the nodes (dark) and the
walls, whose layers are drawn schematically (in the structure the layers are much thinner than the walls).}\label{fig:hc}
\end{figure}

Sigmund \cite{Sigmund00} found two-phase structures whose bulk modulus equals the Hashin--Shtrikman bound exactly; we use
the description in \cite[Sect.~2.2.5]{GS00}.  Take the regular hexagonal tiling and move the hexagons apart, without
changing their size and orientation, so that every two hexagons with a common side are separated by a rectangular strip.
The hexagons are the \emph{cores}, of one phase; every strip is a \emph{wall}, filled with the simple laminate of the two
phases in equal proportions whose layers are parallel to the sides of the cores it joins; the triangles that remain at
the vertices of the tiling are the \emph{nodes}, of the other phase.  The volume fraction $x$ of the node phase, in the nodes
and in the walls together, is called the \emph{node fraction}.  It is varied by the widths of the walls: the cores, the nodes
and the walls occupy the fractions $(1-x)^2$, $x^2$ and $2x(1-x)$ of the plane.
Fig.~\ref{fig:hc} shows the structure for $x=1/4$, $1/2$ and $3/4$.

\emph{The bulk modulus.}  Under a hydrostatic mean strain the fields are piecewise constant \cite{Sigmund00,GS00}, and
$K_*=K_{HS}^\pm(f_1)$.  With cores of phase~2 and nodes of phase~1 ($f_1=x$) the structure lies on the vertical side
$K_*=K_{HS}^+(f_1)$ of $\cB_m(f_1)$ (Section~\ref{sec:cg}), the side of the
generating point $W_1$ of the lower curve ($W_1$ has $y_K=\mu_1$); we compare these structures with the lower curve.  With cores of phase~1 and nodes of phase~2 ($f_1=1-x$)
it lies on the side $K_*=K_{HS}^-(f_1)$, that is $y_K=\mu_2$; we compare these structures with the upper curve.  They cannot reach it: a composite on the upper curve
must have the $Y$-moduli $Q_0$, with $y_K=y_0=0.209426$ (Section~\ref{sec:points}).

\emph{The shear modulus} is computed numerically, by finite elements.  The walls are replaced by a homogeneous anisotropic material with
the effective tensor of the laminate (Appendix~\ref{sec:num}).

\subsubsection{Optimised honeycomb cells}\label{sec:cells}
Hexagonal cells with the $120^\circ$ rotational symmetry, filled with rank-2 laminates, were fitted to points of the coupled bounds at a prescribed
volume fraction by {\L}ukasiak~\cite{Lukasiak17}.  Yera et al.~\cite{Yera20} optimised the topology of periodic
two-phase cells with the symmetries of the hexagonal system to bring their moduli close to these bounds.

\emph{The design space.}  We start from the periodic cell of the honeycomb structure and allow every element of a
triangular mesh of the cell (the \emph{design mesh}) to
hold a simple laminate of the two phases, with the fraction $\rho\in[0,1]$ of phase~1 and the angle $\beta$ of the normal
$n=(\cos\beta,\sin\beta)$ to its layers.  For $\rho=0$ and $\rho=1$ the element is a
pure phase.  So the honeycomb structure itself (pure phases in the cores and the nodes, $\rho=1/2$ in the walls, with the
layers parallel to the sides of the cores) is a
point of the design space, and so are structures of the same kind with other shapes of the cores, nodes and walls,
up to the resolution of the mesh.

\emph{The symmetry.}  The period is a rectangle with the side ratio $\sqrt3$ that contains two cores.  The design is
required to be invariant under the rotation by $120^\circ$ about the centre
of a core (the normals rotate
with it) and under the translation that maps one core to the other; the lattice is then hexagonal and the effective tensor is
isotropic exactly, because a three-fold symmetry removes the harmonics of orders two and four of a planar elasticity
tensor.  The design meshes have $4\,608$ to $294\,912$ elements.

\emph{The optimisation.}  Every optimisation starts from a honeycomb structure, and the optimised cell is labelled by the node fraction $x$ of this structure.
For the lower curve the starting structures have cores of phase~2 and $18$ node fractions from $x=1/48$ to $31/32$, for the upper curve cores of phase~1 and $13$ node
fractions from $x=1/64$ to $31/32$.  Instead of prescribing $K_*$ we maximise the linear function $\nu\cdot(K_*,\mu_*)$,
where $\nu$ is the outward normal of the boundary curve at the bulk modulus $K_h$ of the starting structure:
the design moves towards the curve in the direction of its normal (for the upper curve, and for the three smallest node fractions of the lower curve, a term that keeps $K_*$ near $K_h$ is subtracted).  The moduli of a design are
computed by finite elements on meshes
finer than the design mesh, and the values on the finest of them are reported.  Refining the finite-element mesh lowers the computed moduli.  On the upper curve this increases the gaps, so the gaps reported there are underestimated; on the
lower curve the change is small.  The details are given in Appendix~\ref{sec:num}.

\subsubsection{Results}\label{sec:results}
\begin{figure}[!t]\centering
\includegraphics[width=0.85\textwidth,trim=0 10 0 0,clip]{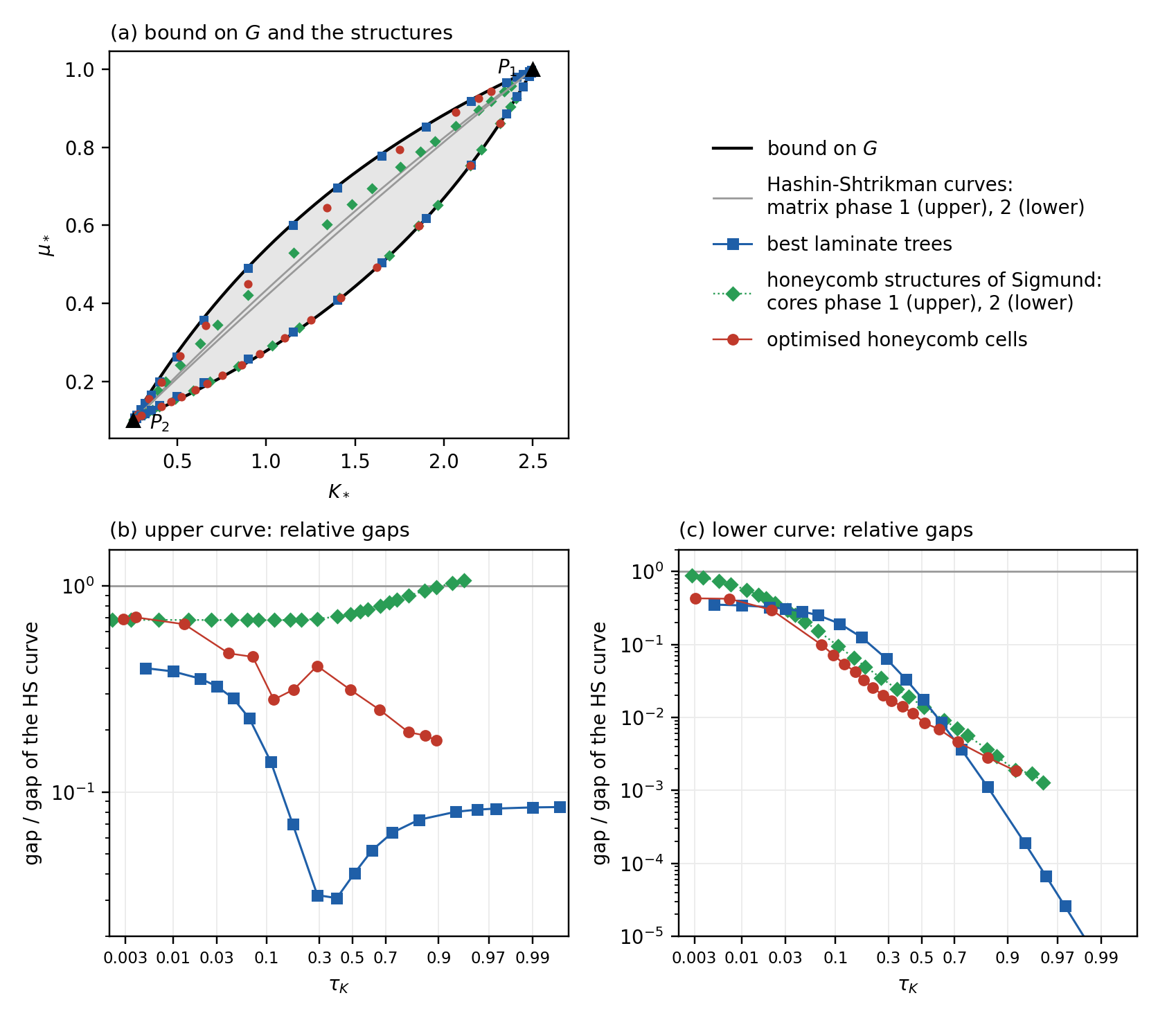}
\caption{Well-ordered example, all volume fractions.  (a) The bound on $G$, the Hashin--Shtrikman curves and the structures.
(b), (c) The relative gaps at the upper and at the lower curve: the gap of a structure divided by the distance between the bound and the nearer Hashin--Shtrikman curve
at the same $K_*$ (grey line: ratio $1$).  The horizontal axis is $\tau_K=(K_*-K_2)/(K_1-K_2)$, on the scale of $\ln[\tau_K/(1-\tau_K)]$, which shows the parts near the two phases;
in (c) the line of the laminate trees continues below the frame near the stiff phase.  For the optimised cells the finest design mesh computed is shown for
each node fraction.}\label{fig:gIV}
\end{figure}

Table~\ref{tab:gIV} gives the bound and the gaps at nine of the $19$ values of $K_*$ of the laminate search, and Fig.~\ref{fig:gIV} shows the three types of structures
over the whole interval, up to the phases.  The two curves meet at the phases, and all gaps tend to zero there.  So in the figure each gap is divided by the
distance between the bound and the nearer Hashin--Shtrikman curve at the same $K_*$ (its matrix is phase~1 for the upper and phase~2 for the lower curve).  We call this ratio the \emph{relative gap}; if it is $1$ or larger, the structure is not closer than the rank-3 laminates.

\begin{table}[t]\centering\small
\caption{Well-ordered example: the bound on $\mu_*$ and the gaps (in units of $10^{-3}$) of the best laminate trees, of the honeycomb structures
(cores of phase~1 for the upper curve, of phase~2 for the lower) and, on the lower curve, of the optimised honeycomb cells
(for each node fraction the finest design mesh computed).  The gaps of the honeycomb structures and of the cells are interpolated in $K_*$
between the computed structures (Appendix~\ref{sec:num}); a dash: outside the computed range.  For each $K_*$ the smallest gap at each curve is in
bold.}\label{tab:gIV}
\begin{tabular}{r|rrr|rrrr}
\toprule
 & \multicolumn{3}{c|}{upper curve} & \multicolumn{4}{c}{lower curve}\\
$K_*$ & bound & trees & honeycomb & bound & trees & honeycomb & cells\\
\midrule
0.40 & 0.2082 & $\mathbf{8.70}$ & 26.09 & 0.1306 & 8.71 & 5.29 & $\mathbf{3.72}$\\
0.65 & 0.3633 & $\mathbf{5.63}$ & 54.99 & 0.1868 & 10.73 & 4.65 & $\mathbf{2.96}$\\
0.90 & 0.4936 & $\mathbf{3.23}$ & 70.57 & 0.2503 & 8.12 & 3.92 & $\mathbf{2.38}$\\
1.15 & 0.6044 & $\mathbf{3.31}$ & 76.70 & 0.3228 & 5.27 & 3.20 & $\mathbf{2.07}$\\
1.40 & 0.7000 & $\mathbf{4.15}$ & 75.83 & 0.4063 & 3.05 & 2.46 & $\mathbf{1.51}$\\
1.65 & 0.7832 & $\mathbf{4.65}$ & 69.25 & 0.5036 & 1.51 & 1.72 & $\mathbf{1.16}$\\
1.90 & 0.8562 & $\mathbf{4.34}$ & 57.31 & 0.6182 & $\mathbf{0.580}$ & 1.02 & 0.689\\
2.15 & 0.9209 & $\mathbf{3.12}$ & 39.48 & 0.7554 & $\mathbf{0.128}$ & 0.417 & 0.324\\
2.35 & 0.9676 & $\mathbf{1.52}$ & 19.77 & 0.8862 & $\mathbf{0.011}$ & 0.106 & --\\
\bottomrule
\end{tabular}
\end{table}

\begin{figure}[!t]\centering
\includegraphics[width=0.85\textwidth,trim=0 10 0 0,clip]{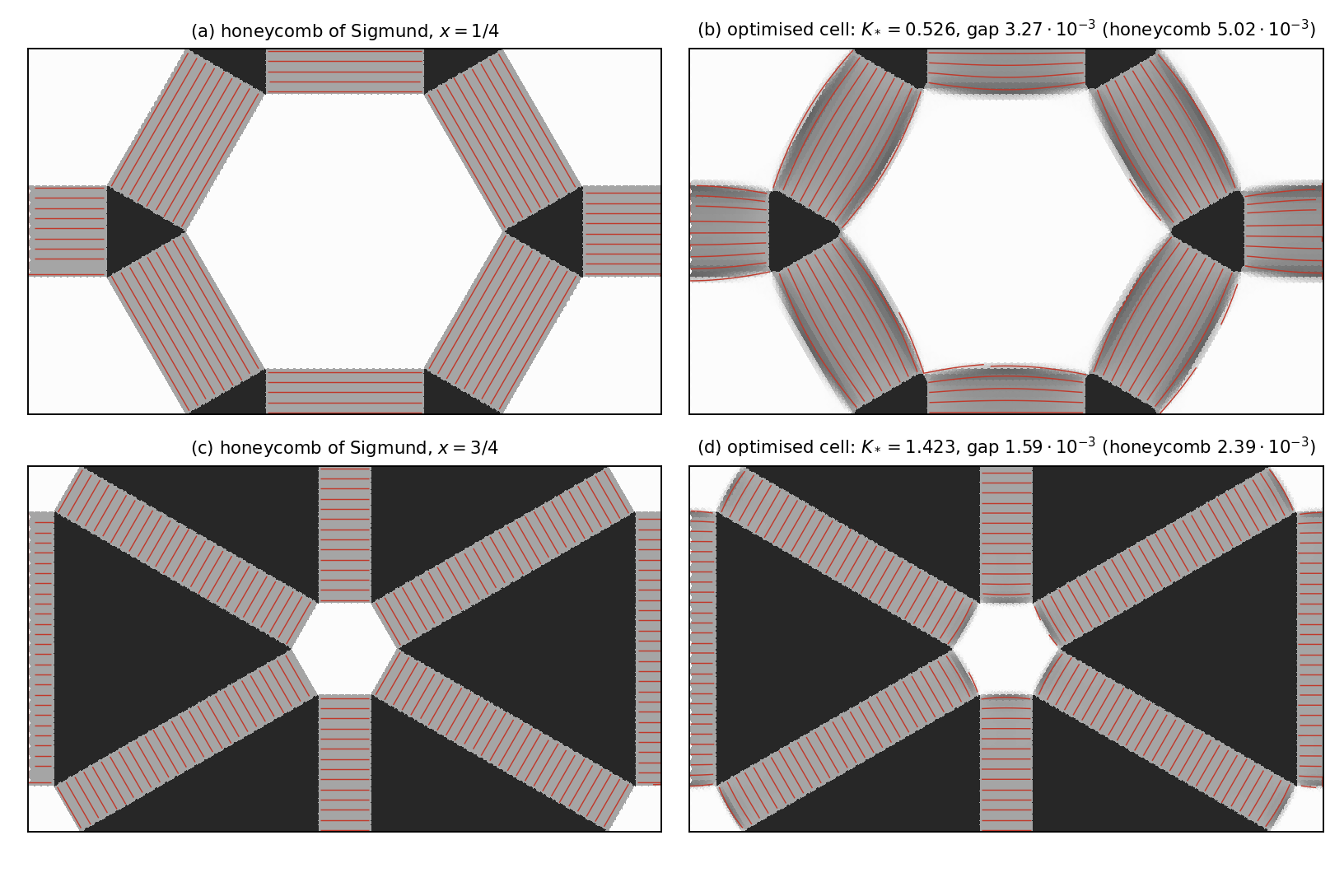}
\caption{Well-ordered example, lower curve.  (a), (c): the honeycomb structures of Sigmund with cores of phase~2 and the node
fractions $x=1/4$ and $3/4$; (b), (d): the optimised cells started from them; one period, design mesh of $73\,728$ elements.  Grey
level: the fraction $\rho$ of phase~1 (white: phase~2, black: phase~1); red lines: the direction of the layers in the laminate elements.
The titles of (b), (d) give $K_*$ and the gap of the cell and, in brackets, the gap of the honeycomb structures at the same $K_*$.  For $x=3/4$
Table~\ref{tab:gIV} and Fig.~\ref{fig:gIV} use a finer design mesh, with a smaller gap.}\label{fig:cell}
\end{figure}

\emph{Lower curve: laminate trees and honeycomb structures.}  From $K_*\approx0.32$ to $1.56$ ($\tau_K$ from $0.03$ to $0.58$) the honeycomb structures with cores of phase~2 come closer than all
laminate trees found, and outside this interval the trees are closer.  Between $K_*=0.4$ and $1.4$ the gap of the best tree found is $1.2$ to $2.3$ times that of the honeycomb structures.
Towards the stiff phase the gap of the trees falls to $1.3\cdot10^{-4}$ at $K_*=2.15$.  When $K_*$ tends to $K_2$, their relative gap stays near $0.35$,
and that of the honeycomb structures grows (Fig.~\ref{fig:gIV}c).

\emph{Lower curve: optimised cells.}  The optimised cells are the closest structures found from
$K_*\approx0.29$ to $1.82$ ($\tau_K$ from about $0.017$ to $0.70$).  Their gap is up to $3.7$ times smaller than that of the best tree found, at $K_*\approx0.67$.
For the node fractions from $x=1/8$ to $7/8$ it is $0.60$ to $0.70$ times that of the honeycomb structures at the same $K_*$.  Outside this range of $K_*$, near both
phases, the trees are closer (Table~\ref{tab:gIV}, Fig.~\ref{fig:gIV}c; the numbers are given in Appendix~\ref{sec:num}).  The gaps still decrease as the design mesh is
refined (at $x=1/2$ from $2.82\cdot10^{-3}$ to $2.44\cdot10^{-3}$ between the design meshes of $4\,608$ and $294\,912$
elements, and similarly at the other node fractions), so the values reported are not converged in the design, and
cells of this kind can come closer.  The optimised designs keep the topology of the
honeycomb structure (Fig.~\ref{fig:cell}): the cores and the nodes stay pure phases, their corners are rounded, and
the walls stay laminates with the layers nearly parallel to the sides of the cores, but their composition varies.

\emph{Upper curve: laminate trees and honeycomb structures.}  At all $19$ values of $K_*$ the best laminate trees are the closest structures found.  At the values of Table~\ref{tab:gIV} their gaps are
$1.5\cdot10^{-3}$ to $8.7\cdot10^{-3}$; their relative gap is about $0.40$ near the soft phase and $0.08$ near the stiff one.
The honeycomb structures with cores of phase~1 cannot reach the curve (Section~\ref{sec:hc}); at the values of $K_*$ of Table~\ref{tab:gIV} they stay
$2.0\cdot10^{-2}$ to $7.7\cdot10^{-2}$ below it, and near the stiff phase they are farther from it than the rank-3 laminates (Fig.~\ref{fig:gIV}b).

\emph{Upper curve: optimised cells.}  The optimised cells come closer than the honeycomb structures at
eleven of the $13$ node fractions, with $0.18$ to $0.95$ times their gaps; at $x=15/16$ and $31/32$, near the soft phase, the gaps are equal within three per cent.
But the laminate trees are $1.6$ to $13$ times closer than the cells (Fig.~\ref{fig:gIV}b; the numbers are given in Appendix~\ref{sec:num}).

So structures that are not laminates are the closest ones found only along a part of the lower curve, for $0.29<K_*<1.82$.  Along the rest of it, near both phases, and along the whole upper curve the laminate trees are the closest structures found.

Both boundary curves are approached far more closely than by the rank-3 laminates~(\ref{eq:HS}): the HS curve
(Section~\ref{sec:badly}) with the matrix of phase~1 is up to $0.108$ below the upper curve, and the HS curve with the
matrix of phase~2 up to $0.177$ above the lower curve.

\section{Summary}\label{sec:discussion}
We found the explicit form of the bound on the isotropic part of the $G$-closure of two isotropic elastic materials in two dimensions. For badly ordered
phases the bound is exact, and its two boundary curves are attained by rank-3 laminates.  For well-ordered phases
composites that attain the bound are not known.  The numerical investigation indicates that the bound is rather tight: in a specific example we found composites
that cover $96.6$ per cent of the area of $\cB$ (Appendix~\ref{sec:num}); only $1.0$ per cent along the lower curve and $2.4$ per cent along the upper one are not covered. 
The largest difference is $3.3$ per cent of $\mu_*$ at the lower curve and $4.5$ per cent at the upper curve.
The closest structures found at the upper curve are laminates.  At the lower curve the optimised honeycomb cells, which are not laminates, are closer than all laminates found
for $0.29<K_*<1.82$, that is in the larger part of the interval $0.25\le K_*\le2.5$ between the phases; near the two phases the laminates are closer.
So the bound describes the set $G$ well in this example, even if it is not exact. R code that computes the bounds for any pair of materials is given in Appendix~\ref{sec:code}.

\paragraph{Use of AI.}  The numerical analyses and analytical calculations, the computer code that produced the figures,
and the draft of the text were done with the large language models Claude Opus~5.5, Claude Opus~5.6 and Claude Fable~5.2 (Anthropic) between September and December 2026, under
the close supervision of the author.  The author posed the problems, chose the approach and interpreted the
results.  The author verified the results, checked the references and edited the text, and takes full
responsibility for the content of this paper.

\appendix
\section{Details of the direct proof}\label{sec:crit}
\emph{The choice of the axes} (Section~\ref{sec:direct}).  When the axes are rotated by the angle $\varphi$, the components $(a_1,a_2,a_3)$ of every field in the basis~(\ref{eq:basis}) become
$(a_1,\ a_2\cos2\varphi+a_3\sin2\varphi,\ -a_2\sin2\varphi+a_3\cos2\varphi)$, and we combine the two shear fields with the same coefficients.  Then $E_1$ does not change, the vectors $(E_2,E_3)$ and $(E_4,E_7)$ are rotated by
the same angle, and so are the rows and the columns of the table of $E_5,E_6,E_8,E_9$; so $E_5+E_9$, $E_6-E_8$ and
$E_5^2+E_6^2+E_8^2+E_9^2$ do not change.  Each of the four
forms $\boldsymbol E\cdot\boldsymbol T\cdot\boldsymbol E$ depends only on the products of $E_1$, $E_5+E_9$ and $E_6-E_8$, on the lengths and the scalar product of the two vectors, and on the
sum of the four squares; here $2(E_5E_9-E_6E_8)=(E_5+E_9)^2+(E_6-E_8)^2-(E_5^2+E_6^2+E_8^2+E_9^2)$.  So
it does not change.

\emph{Badly ordered phases.}  For the solution~(\ref{eq:eee4}) of the equations~(\ref{eq:eee3}) the inequalities~(\ref{eq:eee1}) and the conditions $t_4\ge0$, $t_2>0$,
$t_1+t_2>0$ of Section~\ref{sec:eee} hold, because
\[
\begin{gathered}
2K_1-t_1=\frac{2(K_1-K_2)\Lambda_1}{\Delta_1},\qquad 2K_2-t_1=\frac{4\mu_1(K_1-K_2)(K_2+\mu_1)}{\Delta_1},\\
t_2=\frac{2\mu_1[(K_1-K_2)(\mu_1+\mu_2)+\mu_1(\mu_2-\mu_1)]}{\Delta_1},\qquad t_1+t_2=\frac{K_1+\mu_1}{\mu_1}\,t_4
\end{gathered}
\]
and $t_4$ are positive, and $2\mu_2-t_2>2\mu_1-t_2=t_4$.
For the solution~(\ref{eq:sss2}), (\ref{eq:sss3}) the inequalities~(\ref{eq:sss1}) and $t_3\ge0$ hold too: $t_3>0$, $\frac1{2\mu_1}-t_1>\frac1{2\mu_2}-t_1=t_3$, and
\[
\frac1{2K_1}+t_1=\frac{\mu_1(K_1-K_2)(K_1+\mu_2)}{K_1\Delta_2}>0,\qquad \frac1{2K_2}+t_1=\frac{(K_1-K_2)\Lambda_2}{2K_2\Delta_2}>0 .
\]

\emph{A matrix of order two.}  In both cases of well-ordered phases the condition of quasiconvexity is reduced to the matrix
\begin{equation}\label{eq:M}
M(\xi,\eta)=\begin{pmatrix}\alpha_0-\alpha_1\xi-\alpha_2\eta&\sqrt{\alpha_1\beta_1\xi(1+\xi)}-\sqrt{\alpha_2\beta_2\eta(1+\eta)}\\
\sqrt{\alpha_1\beta_1\xi(1+\xi)}-\sqrt{\alpha_2\beta_2\eta(1+\eta)}&\beta_0-\beta_1\xi-\beta_2\eta\end{pmatrix}
\end{equation}
with positive coefficients.  Its critical values are given by the following lemma.

\begin{lemma}\label{lem:M}
Let $\alpha_0,\dots,\beta_2$ be positive, $\alpha=\alpha_0+\alpha_1+\alpha_2$, $\beta=\beta_0+\beta_1+\beta_2$, and let
\begin{equation}\label{eq:Mc}
\Theta=\alpha_1\alpha_2\beta_0\beta-\beta_1\beta_2\alpha_0\alpha>0 .
\end{equation}
Then the equations
\begin{equation}\label{eq:Mt}
\frac{1+\xi}\xi=\frac{(\alpha_0+\alpha_1)\,\beta}{\alpha_0\,(\beta_0+\beta_2)},\qquad
\frac{1+\eta}\eta=\frac{\alpha_1\alpha_2\,(\beta_0+\beta_2)\,\beta}{\alpha_0\,(\alpha_0+\alpha_1)\,\beta_1\beta_2}
\end{equation}
define positive numbers $\xi$ and $\eta$, and for these numbers $M(\xi,\eta)\ge0$ and $\det M(\xi,\eta)=0$.
\end{lemma}
\begin{proof}
Let $Z=\alpha_0\beta_1+\alpha_1\beta$ and $\Omega=\alpha_1\alpha_2(\beta_0+\beta_2)\beta-\alpha_0(\alpha_0+\alpha_1)\beta_1\beta_2$.  Then $Z>0$, and
$\Omega>\Theta>0$, because $\beta_0+\beta_2>\beta_0$ and $\alpha_0+\alpha_1<\alpha$.  By~(\ref{eq:Mt})
\[
\xi=\frac{\alpha_0(\beta_0+\beta_2)}Z,\qquad 1+\xi=\frac{(\alpha_0+\alpha_1)\beta}Z,\qquad
\eta=\frac{\alpha_0(\alpha_0+\alpha_1)\beta_1\beta_2}\Omega,\qquad 1+\eta=\frac{\alpha_1\alpha_2(\beta_0+\beta_2)\beta}\Omega .
\]
The substitution of these values in~(\ref{eq:M}) gives
\[
M(\xi,\eta)=\frac\Theta{Z\,\Omega}\begin{pmatrix}g^2&gh\\gh&h^2\end{pmatrix},\qquad
g^2=\alpha_0(\alpha_0+\alpha_1)\beta_1,\quad h^2=\alpha_1(\beta_0+\beta_2)\beta ,
\]
with $g,h>0$.  This matrix is nonnegative, and its determinant is zero.
\end{proof}

\emph{Well-ordered phases, the lower curve.}  Let $t_6<2\mu_2$.  We eliminate the last
variable of the block: (\ref{eq:see3}) holds if and only if
\[
\begin{pmatrix}t_1+t_2-\dfrac{t_4^2}{2\mu_2-t_6}&\dfrac{2\mu_2t_4}{2\mu_2-t_6}-t_5\\[2mm]
\dfrac{2\mu_2t_4}{2\mu_2-t_6}-t_5&t_3+2\mu_2-\dfrac{2\mu_2t_6}{2\mu_2-t_6}\end{pmatrix}\ \ge\ 0 .
\]
We replace $\theta$ by $\xi>0$,
\begin{equation}\label{eq:see4}
\theta=\frac{2\mu_2\xi}{\mu_1+\mu_2+(\mu_1-\mu_2)\xi},\qquad\text{that is}\qquad
\frac{1+\theta}\theta=\frac{\mu_1+\mu_2}{2\mu_2}\,\frac{1+\xi}\xi ;
\end{equation}
then $t_6=(\mu_1-\mu_2)\theta<2\mu_2$ for all $\xi$,
and the last matrix is $M(\xi,\eta)$ with the coefficients
\begin{equation}\label{eq:see5}
\begin{aligned}
\alpha_0&=\frac1{2K_1}+\frac1{2\mu_1},&\quad\alpha_1&=\kappa,&\quad\alpha_2&=m,\\
\beta_0&=2(K_2+\mu_2),&\beta_1&=\frac{2\mu_2(\mu_1-\mu_2)}{\mu_1+\mu_2},&\beta_2&=2(K_1-K_2).
\end{aligned}
\end{equation}
For the coefficients~(\ref{eq:see5}) the condition~(\ref{eq:Mc}) is equivalent to $\Lambda_1>\mu_2(K_1+\mu_1)$, which is true.
So we can use Lemma~\ref{lem:M}, and~(\ref{eq:Mt}) and~(\ref{eq:see4}) give the values~(\ref{eq:see6}).

\emph{Well-ordered phases, the upper curve, the second matrix~(\ref{eq:ess3}).}  Its determinant is
\[
t_2\Big(t_3+\frac1{2\mu_1}\Big)-t_5^2=2\mu_2\Big(\frac1{2K_1}+\frac1{2\mu_1}\Big)\,\eta\,\Big[\frac{1+\eta}\eta-\frac{1+\eta_0}{\eta_0}\Big]
\]
with $\eta_0$ from~(\ref{eq:eta0}), so this matrix is nonnegative if and only if $\eta\le\eta_0$: at $\eta=\eta_0$ the element
\begin{equation}\label{eq:ess5}
t_3+\frac1{2\mu_1}=\frac{(\mu_1-\mu_2)(K_1+\mu_1)(K_2+\mu_1)}{2\mu_1[K_1\mu_1(K_2+\mu_1)-K_2\mu_2(K_1+\mu_1)]}
\end{equation}
is positive, and so is $t_2$, since the determinant is zero and $t_5>0$; for a smaller $\eta$ both elements are larger.

\emph{Well-ordered phases, the upper curve, the first case.}  The first matrix~(\ref{eq:ess3}) is, up to the sign of the off-diagonal element, the matrix $M(\theta,\eta)$ of~(\ref{eq:M}) with the coefficients
\begin{equation}\label{eq:ess4}
\begin{aligned}
\alpha_0&=2(K_2+\mu_2),&\quad\alpha_1&=2(K_1-K_2),&\quad\alpha_2&=2(\mu_1-\mu_2),\\
\beta_0&=\frac1{2K_1}+\frac1{2\mu_1},&\beta_1&=\tfrac12m,&\beta_2&=\kappa .
\end{aligned}
\end{equation}
The condition~(\ref{eq:Mc}) is equivalent to $\Lambda_2>\mu_1(K_2+\mu_2)$, which is true, and~(\ref{eq:Mt}) gives the values~(\ref{eq:ess6}).

\emph{Well-ordered phases, the upper curve, the second case.}  With
$x=\sqrt{(1+\theta)/\theta}$ and $\eta=\eta_0$,
\begin{equation}\label{eq:ess7}
\frac{\det M(\theta,\eta_0)}{\theta\eta_0}=a\,x^2+2b\,x-d,
\end{equation}
where
\[
\begin{gathered}
a=\frac{(\mu_1-\mu_2)(K_2+\mu_1)}{\mu_1\mu_2},\qquad b=\frac{(K_1-K_2)(\mu_1-\mu_2)}{K_2\mu_2}\sqrt{\frac{K_2+\mu_1}{2(K_1+\mu_1)}},\\
d=\frac{\mu_1(K_1+\mu_2)(K_2+\mu_1)\Lambda_1-\mu_2(K_1+\mu_1)^2\Lambda_2}{2K_2\mu_1\mu_2^2(K_1+\mu_1)} .
\end{gathered}
\]
Let $\theta$ grow from zero; then $x$ decreases from infinity.  At $\theta=0$ the matrix $M(\theta,\eta_0)$ is positive definite: by~(\ref{eq:ess3}) its first element is $2K_2+t_2>0$, and its
determinant is $2K_2(t_3+\frac1{2\mu_1})>0$, because the second matrix~(\ref{eq:ess3}) is singular.  For large $\theta$ the first element is negative.  So $\det M$ vanishes at some $\theta>0$.  Since $a,b>0$, the right side
of~(\ref{eq:ess7}) increases with $x>0$, so this value of $\theta$ is unique, and $M\ge0$ up to it.  We take this critical $\theta$.  After the substitution
of~(\ref{eq:ess8}) the equation $ax^2+2bx=d$ becomes $q(y_0)=0$, up to a factor, so its positive root is~(\ref{eq:ess8}).

\section{Details of the numerical calculations}\label{sec:num}
\emph{The rectangle of the polycrystals} (Section~\ref{sec:lam}).  In the axes of $O$, with $o_1=O_{1111}$, $o_2=O_{2222}$, $o_3=O_{1122}$,
$o_4=O_{1212}$ and $\Delta=o_1o_2-o_3^2$,
\[
K_-=\frac{\Delta}{o_1+o_2-2o_3},\qquad K_+=\frac{\sqrt{o_1o_2}+o_3}2
\]
($K_-$ is the Reuss average), and $\mu_-$, $\mu_+$ are the smaller and the larger of
\[
\frac{\Delta}{2(o_3-o_2)+2\sqrt{o_2\,(o_1+o_2-2o_3+\Delta/o_4)}}\qquad\text{and}\qquad
\frac{\Delta}{2(o_3-o_1)+2\sqrt{o_1\,(o_1+o_2-2o_3+\Delta/o_4)}} .
\]

\emph{The search for laminates} (Section~\ref{sec:lam}).  The method is sequential quadratic programming with exact
gradients.  The proportions, the normals and the angle $\alpha$ were optimised together, for both choices of the normal of the mirror step, at each of the $19$ values of $K_*$.  The starting points
were random trees with $6$ to $30$ leaves, and sequential laminates with $6$ to $24$ thin layers.  In these laminates the
layers are added one after another to one of the phases (phase~1 for the lower curve, phase~2 for the upper one), with the normals in turn at
$0^\circ$, $60^\circ$ and $120^\circ$ (in some of the runs in six directions $30^\circ$ apart).  Every added layer is a
simple laminate of the two phases, and its own layers are perpendicular to the interface with the composite built so far.
It contains the fraction $(1+\varphi)/2$ of the other phase, where $\varphi$ is the fraction of the other phase in the composite built so far; in some
of the runs for the lower curve these fractions were optimised first.

Then the trees themselves were changed.  At every $K_*$ the four best trees were kept; one of them was changed and
optimised again, and an improved tree was continued to the neighbouring values of $K_*$.  The changes were: thin layers
of a phase or of a simple laminate, added where they improve $\mu_*$ most to the first order or at random; a part of the
tree replaced by a part of another tree; and the order of two laminations changed.  Two such searches, one of them
started from random trees only, were made independently: their gaps differ by $1$ per cent in the median on
the upper curve, by $0.3$ per cent on the lower one, and by at most $3$ per cent.  The trees of both were then improved together.  At first at most
$33$ leaves were allowed, at the end up to $49$; this lowered the gaps by $0.9$ per cent in the median on the upper curve and by $0.5$ per
cent on the lower one.

\emph{An independent check.}  The moduli of the best trees were recomputed with an independently written code for the
lamination, the mirror step and the rectangle; the values of $\mu_*$ agree to $10^{-15}$.

\emph{The shear modulus of the honeycomb structures} (Section~\ref{sec:hc}).  The cell problem, with the homogenised walls (the tensor~(\ref{eq:ML}) below with $\rho=1/2$), is solved with linear finite elements on meshes that contain all interfaces.  On every mesh
$K_*$ is the Hashin--Shtrikman value up to the accuracy of the solver, because the piecewise-constant solution belongs to
the finite-element space.  Conforming elements overestimate the energy, so the computed $\mu_*$ decreases as the mesh is
refined; we extrapolate from the three finest meshes, and the extrapolated values differ from those on the finest mesh
by at most $7\cdot10^{-5}$.  For the thinnest walls, near the phases, only one or two meshes were used, and the value on the finer one is given.

\emph{The optimised cells} (Section~\ref{sec:cells}).  The elasticity tensor of the simple laminate in an element is \cite{FrancfortMurat86,GC87}, \cite[Ch.~9]{MiltonBook}
\begin{equation}\label{eq:ML}
C=C_2+\rho\,(C_1-C_2)\Big[I+(1-\rho)\,N\big(N^{\mathsf T}C_2N\big)^{-1}N^{\mathsf T}(C_1-C_2)\Big]^{-1},\qquad
N=\begin{pmatrix}n_1&0&n_2\\0&n_2&n_1\end{pmatrix}^{\mathsf T},
\end{equation}
where $C_1$, $C_2$ are the tensors of the phases, in the engineering notation $(\varepsilon_{11},\varepsilon_{22},2\varepsilon_{12})$, $n=(n_1,n_2)$ is the normal to the layers, and $I$ is the unit matrix.
We take the regular triangular mesh of the period with $12M^2$ triangles, where $M$ is an integer, divide every side into $r$ parts
and divide every triangle obtained by its medians into six.  The honeycomb structures with the node fractions $x=k/M$, with integer $k$, are drawn exactly on the resulting mesh, which has
$72M^2r^2$ design elements; the symmetry leaves one
sixth of them independent, with two parameters
each.  We use $M=4$ to $64$ and design meshes of $4\,608$ to $294\,912$ elements (up to $49\,152$
independent elements and $98\,304$ parameters).  The $18$ node fractions of the starting structures for the lower curve are
$x=k/16$, $k=1,\dots,15$, and $x=1/48$, $1/32$, $31/32$; the $13$ node fractions for the upper curve are $x=k/8$, $k=1,\dots,7$, and
$x=1/64$, $1/48$, $1/32$, $1/16$, $15/16$, $31/32$.  The cell problem is solved with linear finite elements on a mesh two
or four times finer in each direction than the design mesh.  The gradient with respect to all parameters is computed from the energy
identity $\partial C_*/\partial C_e=|e|\,\varepsilon_e\varepsilon_e^{\mathsf T}$, where $C_e$ is the tensor~(\ref{eq:ML}) of the element $e$, $|e|$ is its area fraction
and $\varepsilon_e$ are the strains of the cell problems in it, and from the derivatives of~(\ref{eq:ML}) with
respect to $\rho$ and $\beta$, taken by finite differences in each element.

\emph{The objective.}  In the example the lower curve is convex and the upper curve concave, by~(\ref{eq:curve}) with
$c_{\max}>1>c_{\min}$.  So $\cB$ is convex, and over $\cB$ the linear function $\nu\cdot(K_*,\mu_*)$ of Section~\ref{sec:cells} is largest at the point of the curve with $K_*=K_h$.  For the upper curve, and for the lower
curve at $x=1/16$, $1/32$ and $1/48$, we subtract $5(K_*-K_h)^2$ from this function (for the upper curve at $x=31/32$, $100(K_*-K_h)^2$); without this term the design slides along the curve towards a pure phase.

\emph{The optimisation.}  The maximisation is done by the quasi-Newton method L-BFGS-B
with the bounds $0\le\rho\le1$, in up to four passes.  In a pure element $\beta$ has no effect, so before every pass each
pure element is given the direction, among $36$, in which moving $\rho$ away from $0$ or $1$ increases the objective
fastest.  Mild random
perturbations of the start at $x=1/2$ and $5/8$ gave the same gaps within two per cent.

\emph{Accuracy.}  The finite-element solution overestimates the energy, and an optimiser can exploit the discretisation.
Therefore the designs on the coarser design meshes, some of
those on the finest, and all designs for the upper curve were solved again on finite-element meshes up
to $16$ times finer in each direction than the design mesh, with up to $4.7\cdot10^6$ elements.  For the lower curve the last refinement changed $\mu_*$ by at most $6\cdot10^{-5}$.  For the upper
curve the last refinement (by a factor of $2$, or of $1.5$ for $x=1/64$ and $15/16$) increased the gaps by $0.3$ to $9$ per cent, most at small node fractions.

\emph{The comparison at the same $K_*$} (Section~\ref{sec:results}).  The laminate trees are computed at the $19$ values of $K_*$ of the search, the honeycomb structures at the values $K_*=K_{HS}^\pm(f_1)$ of their node fractions,
and every optimised cell at the value of $K_*$ that its optimisation gives.  Between these values we interpolate the gap divided by $\tau_K(1-\tau_K)$: for the
honeycomb structures by a cubic spline in $\tau_K$, and for the laminate trees its logarithm by a cubic spline in $\ln[\tau_K/(1-\tau_K)]$.  For the
optimised cells the ratio of their gap to that of the honeycomb structures is interpolated linearly in $\ln[\tau_K/(1-\tau_K)]$.
For example, at $K_*=1.4$ the bound is $0.4063\le\mu_*\le0.7000$.  At the lower curve the honeycomb structure with the node fraction $x\approx3/4$ has $\mu_*=0.4088$, the optimised cells have $0.4078$, and the best laminate tree, with $49$ leaves and $f_1=0.75$, has $0.4094$.  At the upper curve the highest value found is $0.6958$,
by a laminate tree with $40$ leaves and $f_1=0.87$.

\emph{The ends of the lower curve.}  When $K_*$ tends to $K_2$, the relative gap of the honeycomb structures grows and tends to $1.14$, as for the rank-3 laminates with the matrix of phase~1; in this limit phase~1 forms thin layers in all these structures.
The ratio of the gap of an optimised cell to that of the honeycomb structures at the same $K_*$
is $0.76$ at $x=1/16$, $0.78$ at $x=15/16$, $0.98$ at $x=31/32$, and $0.63$ and $0.50$ at $x=1/32$ and $1/48$.  At $x=7/8$ ($K_*=1.861$) the laminate trees are slightly closer than the optimised cell
($0.69\cdot10^{-3}$ against $0.75\cdot10^{-3}$); at $x=15/16$
($K_*=2.147$) their gap is $1.3\cdot10^{-4}$, against
$3.3\cdot10^{-4}$, and at $x=31/32$ the ratio of the gaps is about $6$.  At the other end, at $x=1/32$ ($K_*=0.266$), the laminate trees are closer ($1.4\cdot10^{-3}$ against $1.7\cdot10^{-3}$); the relative gap of the cells is $0.42$ there and $0.43$ at $x=1/48$, that of the trees about $0.35$.

\emph{The optimised cells at the upper curve.}  The gaps of the optimised cells and of the honeycomb structures are $1.15\cdot10^{-2}$ against $1.67\cdot10^{-2}$ at $K_*=0.34$, and $4.2\cdot10^{-2}$
against $7.0\cdot10^{-2}$ at $K_*=0.90$, where the gap of the best laminate tree is $3.2\cdot10^{-3}$; near the stiff phase, at
$K_*=2.26$, the gap of the cell is $5.2\cdot10^{-3}$.

\emph{The attained part of the bound} (Section~\ref{sec:discussion}).  The structures found at each curve are separate points.  We join them, for the upper and for the lower curve
separately, by the rank-3 laminates~(\ref{eq:HS}) made of two of these structures, or of a structure and a phase, in place of the two phases.  The highest of the curves obtained at the
upper curve and the lowest at the lower curve bound a region, and all its points are attained by mixtures of composites with equal $K_*$, as in Section~\ref{sec:badly}.  The area of
this region and its largest distances from the two curves of the bound are given in Section~\ref{sec:discussion}.

\section{R code for the bounds}\label{sec:code}
The function \texttt{gBounds2d} finds the two curves of Table~\ref{tab:third}.  Its arguments are the moduli $K_1,\mu_1,K_2,\mu_2$; if $K_1<K_2$, the phases are exchanged.  For each curve it returns
the name of the generating point (\texttt{HS1}, \texttt{HS2}, \texttt{W1}, \texttt{W2} or \texttt{(y0,z0)}), the third point $(K_0,\mu_0)$ and the constant $c$ of~(\ref{eq:c0}).  The function \texttt{mBounds} gives the lower and the upper bound on $\mu_*$ at given values of $K_*$.
The function \texttt{plotBounds} draws the two curves in a pdf file, together with the moduli of the phases and a table of the bounds, and prints this table.  The code uses only the standard functions of R; it is also in the
supplementary file \texttt{bounds2d.R}.
\begin{lstlisting}
# The two curves that bound the set of the moduli (k, m) of the isotropic
# planar composites of the phases (k1, m1) and (k2, m2), for all volume
# fractions.  k: plane bulk modulus, m: shear modulus.  Any units, the same
# for all moduli.
gBounds2d <- function(k1, m1, k2, m2) {
  stopifnot(k1 > 0, m1 > 0, k2 > 0, m2 > 0, k1 != k2, m1 != m2)
  if (k1 < k2) return(gBounds2d(k2, m2, k1, m1))  # so that k1 > k2

  # the third points of the two hyperbolas
  third <- function(y, k, m) c(-y, -k*m/(k + 2*m))
  if (m1 < m2) {                                  # badly ordered phases
    lower <- third(m1, k1, m1)
    upper <- third(m2, k2, m2)
    point <- c("HS1", "HS2")
  } else {                                        # well-ordered phases
    lower <- third(m1, k1, m2)
    if (m1^2*(k1 + m2)*(k2 + m2) <=
        m2*(k1 + m1)*(k2*(m1 + m2) + 2*m1*m2)) {
      upper <- third(m2, k2, m1)
      point <- c("W1", "W2")
    } else {
      A  <- k1*k2*(m1 + m2) + k1*m1*(m1 + 2*m2) + m1*m2*(k2 + m1)
      y0 <- m1/A*(k1*m1*m2 + sqrt(k1*m2*(k1*m1^2*m2 + k2*A)))
      g  <- (k2 + m1)*(m1 - m2)*y0
      h  <- m1*m2*(k1 - k2)*(m1 - y0)
      z0 <- m1*(k1*g - h)/((k1 + 2*m1)*g + h)
      upper <- c(-y0, -z0)
      point <- c("W1", "(y0,z0)")
    }
  }
  k0 <- c(lower[1], upper[1])
  m0 <- c(lower[2], upper[2])
  list(phases = list(k1 = k1, m1 = m1, k2 = k2, m2 = m2),
       curves = data.frame(point, k0, m0,
                           c = (k0 - k2)*(m1 - m0)/((k1 - k0)*(m0 - m2)),
                           row.names = c("lower", "upper")))
}

# The bounds on the shear modulus at given values k of the bulk modulus.
mBounds <- function(b, k) {
  q <- b$phases
  t <- (k - q$k2)/(q$k1 - q$k2)
  stopifnot(t >= 0, t <= 1)
  m <- function(c) q$m2 + (q$m1 - q$m2)*t/(t + c*(1 - t))
  data.frame(k, lower = m(b$curves["lower", "c"]),
                upper = m(b$curves["upper", "c"]))
}

# The bounds in a pdf file: the two curves, the moduli of the phases and a
# table of the bounds at n values of the bulk modulus.  The table is also
# printed.
plotBounds <- function(b, file = "bounds2d.pdf", n = 11) {
  q <- b$phases
  k <- c(q$k1, q$k2)
  m <- c(q$m1, q$m2)
  tab <- mBounds(b, seq(q$k2, q$k1, length.out = n))
  g <- mBounds(b, seq(q$k2, q$k1, length.out = 401))
  info <- c("Moduli of the phases",
            sprintf("  phase %d: k = %.6g, m = %.6g", 1:2, k, m), "",
            "Curves",
            sprintf("  %s: %-7s  c = %.6g", rownames(b$curves),
                    b$curves$point, b$curves$c), "",
            "Bounds on m",
            capture.output(print(tab, digits = 6, row.names = FALSE)))

  pdf(file, width = 9, height = 5, title = "Bounds")
  layout(matrix(1:2, 1), widths = c(3, 2))
  par(mar = c(4.5, 4.5, 1, 1), las = 1)
  plot(k, m, type = "n",
       xlim = extendrange(k, f = 0.1), ylim = extendrange(m, f = 0.1),
       xlab = "bulk modulus k", ylab = "shear modulus m")
  polygon(c(g$k, rev(g$k)), c(g$lower, rev(g$upper)),
          col = "grey90", border = NA)
  lines(g$k, g$upper, col = "red", lwd = 2)
  lines(g$k, g$lower, col = "blue", lwd = 2)
  points(k, m, pch = 19)
  text(k, m, c("phase 1", "phase 2"),
       pos = if (m[1] > m[2]) c(3, 1) else c(1, 3))
  legend(if (m[1] > m[2]) "topleft" else "topright", bty = "n", lwd = 2,
         legend = c("upper bound", "lower bound"), col = c("red", "blue"))
  par(mar = c(1, 0, 1, 0))
  plot.new()
  text(0, 1, paste(info, collapse = "\n"), adj = c(0, 1),
       family = "mono", cex = 0.8)
  dev.off()

  print(tab, digits = 6, row.names = FALSE)
  invisible(tab)
}
\end{lstlisting}
For example, for the well-ordered phases $(5/2,1)$ and $(1/4,1/10)$ of Section~\ref{sec:well}:
\begin{lstlisting}
> source("bounds2d.R")
> b <- gBounds2d(2.5, 1, 0.25, 0.1)
> print(b$curves, digits = 6)
        point        k0         m0        c
lower      W1 -1.000000 -0.0925926 2.026099
upper (y0,z0) -0.209426 -0.3320665 0.522773
> mBounds(b, 1.4)
    k   lower     upper
1 1.4 0.40633 0.6999824
> plotBounds(b, "example.pdf", n = 7)
     k    lower    upper
 0.250 0.100000 0.100000
 0.625 0.180859 0.349041
 1.000 0.278140 0.539980
 1.375 0.397413 0.691027
 1.750 0.547083 0.813501
 2.125 0.740469 0.914808
 2.500 1.000000 1.000000
\end{lstlisting}
\end{document}